\documentclass[aps,prx,reprint,amsmath,amssymb,longbibliography,nofootinbib,superscriptaddress]{revtex4-2}
\usepackage[T1]{fontenc}
\usepackage{lmodern}
\usepackage{graphicx,bm,xcolor,booktabs,multirow,refcount}
\usepackage[colorlinks=true,citecolor=blue,urlcolor=blue,linkcolor=blue]{hyperref}
\newcommand{\Prb}{\mathbb P}
\newcommand{\E}{\mathbb E}

\DeclareRobustCommand{\otherref}[1]{\textcolor{cyan}{\getrefnumber{#1}}}
\makeatletter
\DeclareRobustCommand{\othereqref}[1]{\textup{\tagform@{\otherref{#1}}}}
\makeatother
\begin{document}
\title{Statistical Mechanics of Guided Reasoning}
\author{Cheng Shi}
\affiliation{D\'epartement d'Informatique, \'Ecole Normale Sup\'erieure, PSL University, Paris, France}
\author{Liming Pan}
\affiliation{School of Cyber Science and Technology, University of Science and Technology of China, Hefei, China}
\author{Ivan Dokmani\'c}\
\affiliation{Departement Mathematik und Informatik, University of Basel, Basel, Switzerland}
\affiliation{Phaseworks AG, Basel, Switzerland}

\date{December 28, 2026}
 \begin{abstract}
How does the success rate of a language model on reasoning tasks depend on the length of a correct hint? One would expect it to increase, but recent experiments show that the dependence is not monotonic. Indeed, here we show that in both autoregressive and diffusion models the success rate as the hint grows longer can sharply rise, then sharply drop, and then gradually recover.

We then develop a spin-glass theory of this phenomenon. We propose a teacher--student variant of the Hopfield model of associative memory in which the student can arrive at the same answers as the teacher but via different reasoning routes modeled as random perturbations. We use the replica method to derive the precise phase diagram of this model and compute the mean success rate as a function of hint length. The resulting curves faithfully reproduce the characteristic shape observed in large language models. In particular, we show that the sharp rise and drop occur at two successive first-order phase transitions of our model, from the glass phase to the retrieval phase and back to glass. The gradual recovery corresponds to a continuous transition to a third, hint-following phase.

Our theoretical model also suggests a strategy to select problems for post-training. We show that it is more effective to post-train on questions where the model repeatedly gives the same wrong answer than on those where it scatters over many wrong answers. For all three language models we experimented with, this advantage carries over to new problems that share a reasoning step with those used for training.
\end{abstract}
\maketitle

\begin{figure}[t]
\centering
\includegraphics[width=\columnwidth]{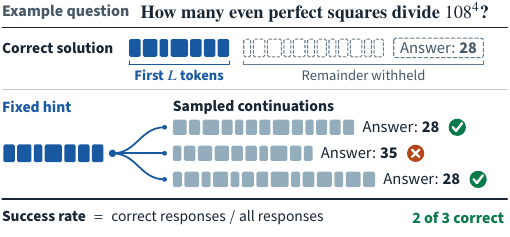}
\caption{Schematic of the hint experiment. The first $L$ tokens of a correct solution are fixed as the hint, and the rest of the response is sampled many times. The success rate is the fraction of responses whose final answer is correct.}
\label{fig:protocol}
\end{figure}

\begin{figure*}[t]
\centering
\includegraphics[width=\textwidth]{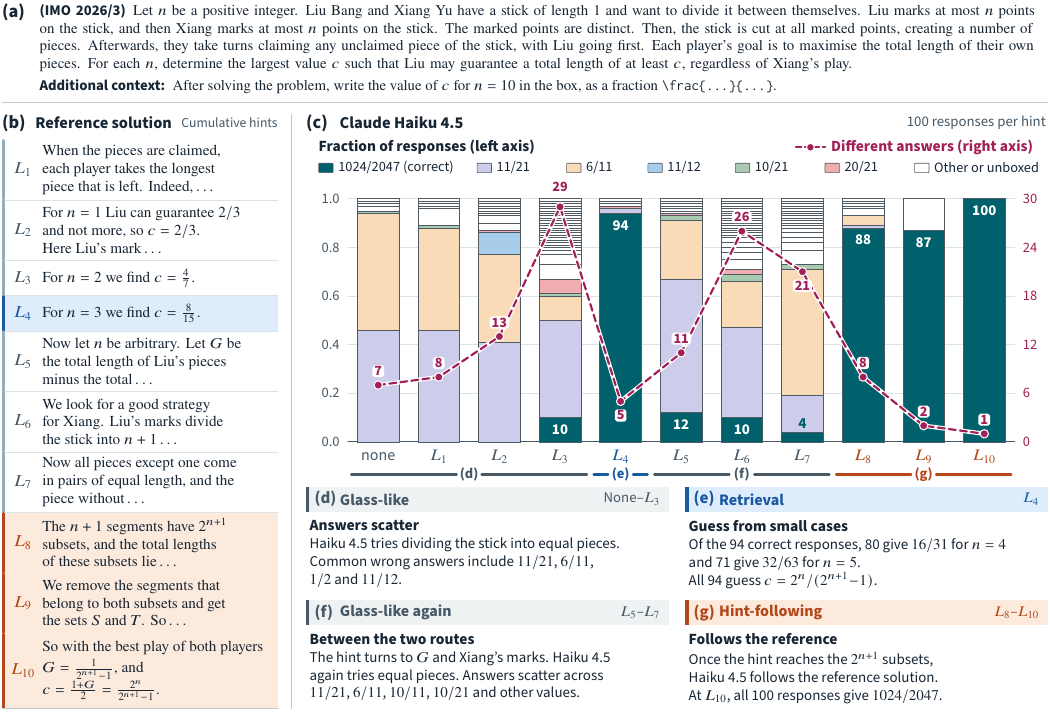}
\caption{One question along the hint. Claude Haiku 4.5 answers Problem~3 of the International Mathematical Olympiad (IMO) 2026, with a reference solution prefilled as the hint. (a) The question; the additional context asks for the value at $n=10$, so that the answers can be checked and the success rate computed automatically. (b) The reference solution cut into ten nested hints; the hint $L_j$ is the solution up to the end of box $j$, and an ellipsis marks text that does not fit in its box. SM Sec.~\otherref{sm-sec:llmimo} gives the prompt and every hint character by character. (c) Final answers of 100 responses at each hint. Teal bars show the fraction of responses with the correct boxed answer $1024/2047$ and are labeled with the counts. Pale segments show frequent wrong answers. White segments show other wrong answers, one per value, and the single unboxed response at $L_4$. The dashed line counts distinct boxed answers (right axis). (d)--(g) Typical responses in the four stages along the hint, labeled by the phases of the model (Sec.~\ref{sec:phases}). The success rate peaks on the model's own route and collapses when the answers scatter again.}
\label{fig:example}
\end{figure*}

\section{Introduction}\label{sec:intro}

Language models are notoriously sensitive to how a question is presented. Adding an irrelevant sentence can make a problem harder to solve~\cite{mirzadeh2025,shi2023irrelevant,levy2024length} and even the spacing and the separators in a prompt can affect accuracy~\cite{sclar2024}. A biased prompt can change the answer without the model ever mentioning the bias in its reasoning~\cite{turpin2023,chen2025unfaithful}.

We focus on a striking sensitivity of LLMs to the length of a hint when solving math problems. Indeed, Fan et al.~\cite{fan2026} observed that a model could answer correctly when given the first few steps of reasoning from another model, but fail when given a few more. Our experiments show that a single correct step can undo almost the entire benefit of all preceding steps. For example, on Problem~3 of the 2026 International Mathematical Olympiad, the success rate of Claude Haiku rises from $0\%$ to $94\%$ and drops to $12\%$ with a single additional (correct!) step given as a hint [Fig.~\ref{fig:example}(c)].

\begin{figure*}[t]
\centering
\includegraphics[width=\textwidth]{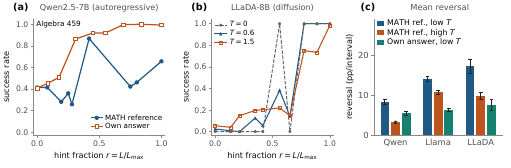}
\caption{Two further questions and many questions. (a) Qwen2.5-7B-Instruct (autoregressive model) on Algebra 459, with a prefix of the reference solution or of its own correct response. (b) LLaDA-8B-Instruct (diffusion model) on Algebra 689, with the same reference prefixes at three temperatures. (c) Mean observed reversal per hint interval, Eq.~\eqref{eq:reversal}, for Qwen, Llama and LLaDA at MATH Levels 5, 4 and 2, respectively. Low temperatures are $0.6$, $0.15$ and $0$, respectively. The high temperature is $1.5$ throughout (c). Whiskers give 95\% bootstrap intervals across problems. In all three models a low-temperature reference hint reverses the success rate more than a high-temperature one or the model's own response.}
\label{fig:llm}
\end{figure*}

To study this effect, we fix a mathematics problem and prefill the response of a language model with the first $L$ tokens of a correct reference solution. We then sample the remainder of the response many times and compute the success rate---the fraction of samples with the correct final answer (Fig.~\ref{fig:protocol}). As the hint length $L$ increases, the success rate can sharply rise, then sharply drop, and then recover [Figs.~\ref{fig:example}(c) and~\ref{fig:llm}]. Every step of the  hint is correct, yet revealing more of it can make the model badly fail. Why does this happen?

Figure~\ref{fig:example} gives an example that points to a possible explanation. We ask the closed-weight model Claude Haiku~4.5 to solve Problem~3 of the 2026 International Mathematical Olympiad. Without a hint, Haiku's responses follow different routes, most of which are wrong. At a certain hint length, the success rate rises sharply as the responses gather on a reasoning route of the model itself, generally different from the reference reasoning encoded in the hint (Fig.~\ref{fig:example}(e)).
When the hint moves on to steps where the reference departs from this route, the answers suddenly scatter again over many wrong values, as without a hint, and the success rate falls sharply, although every step of the hint is correct. Finally as the hint approaches the complete solution, the success rate rises again. The peak is less pronounced at higher sampling temperatures. The success rate also drops less when the hint comes from the model's own correct response (Fig.~\ref{fig:llm}). The sharp drop is observed in both autoregressive and diffusion models when the hint comes from the reference solution [Fig.~\ref{fig:llm}(a,b)].

In this paper we show that a spin-glass model of associative memory explains how a correct hint can first help and then hurt. A configuration of spins represents a response, with one spin for each token and a block of spins for each step of the solution. The couplings encode the associations learned by the language model. The question acts as an external field, and the hint fixes the spins at the start of the response. We sample the remaining spins from the conditional Gibbs distribution at the sampling temperature.

Spin models have been a fruitful tool in many areas, including the theory of learning~\cite{seung1992,engel2001,zdeborova2016} and, more recently, the study of language~\cite{degiuli2019,hou2026focus}. The couplings of a real language model are more complicated, but collective phenomena of this kind need not depend on their details. A spin glass with random couplings, for example, already explains how the success rate of jailbreak attacks on language models grows with the number of samples~\cite{halder2026}. We therefore take a top-down approach and look for the simplest model that reproduces the phenomenology, rather than tracing the computations inside the network one by one, as mechanistic interpretability does~\cite{olah2020,elhage2021,lindsey2025}. An analogous approach has explained other puzzles of deep learning, such as double descent~\cite{belkin2019,shi2024homophily,lu2025icl} and the separation of data across layers~\cite{shi2025springblock}.

An LLM can learn solutions to many different problems. A question can then cue retrieval of its solution from memory. The simplest spin model that does this is the Hopfield model of associative memory~\cite{hopfield1982,amit1985,amit1985pra,amit1987}, for which Hopfield was awarded the Nobel Prize in Physics in 2024. Transformer attention can be interpreted as an update in a modern Hopfield network~\cite{ramsauer2021}. The couplings store each solution as a pattern. The standard Hopfield phase diagram has three phases when the numbers of patterns and spins grow in proportion~\cite{amit1985,amit1987}. In the \emph{retrieval phase}, the spins align with one stored pattern. In the \emph{spin-glass phase}, interference among the stored patterns, known as crosstalk, creates many competing valleys~\cite{mezard1987}. In the high-temperature \emph{paramagnetic phase}, thermal fluctuations dominate.

            Without a hint, the responses follow many routes, as in the glass phase. At the peak they converge on the model's own route, as in retrieval. Higher sampling temperatures weaken the peak, just as increasing the temperature of the Hopfield model suppresses retrieval.

The classical Hopfield model stores the reference solution itself. It therefore fails to capture how a longer correct hint can hurt. Here we propose a teacher--student Hopfield model, in which a growing hint drives phase transitions that make the answers gather or scatter and the success rate rise or fall. The teacher stores the correct solutions. A reference solution is one of these patterns. The student represents the language model and stores its own copy of each pattern. The two patterns agree on the last $k$ spins, which encode the answer. Each earlier spin in the student's pattern differs from its reference value with probability $\epsilon$. We call $\epsilon$ the reasoning mismatch. The student can thus store a different route to the same answer. A reference hint fixes the opening spins to the teacher's values, some of which may conflict with the student's memory. The student samples the remaining spins from its Gibbs distribution conditioned on the hint. By construction, a hint drawn from the student's own pattern agrees with its memory.

Without a hint, the student in Fig.~\ref{fig:phases}(a) is in the glass phase. Its responses occupy different valleys and rarely give the right answer. A short hint favors retrieval because its spins agree more often with the student's stored solution than with responses in the glass phase. Once retrieval has the lower free energy, the student switches to its stored solution at a first-order transition, and the success rate jumps. As the hint grows, the glass phase adjusts to the fixed spins, while retrieval stays close to the student's memory and pays a free-energy cost for each mismatch. At a second first-order transition the student returns to the glass phase. Its answers scatter again and the success rate drops. A longer hint leaves fewer free spins to amplify crosstalk. Through the student's couplings, the fixed spins exert a field on the remaining spins. This field and the external field from the question bias the answer spins toward the correct values. In this \emph{hint-following phase}, the success rate recovers gradually and remains below the retrieval peak [Fig.~\ref{fig:phases}(c)]. The four stages reproduce the sequence in Fig.~\ref{fig:example}.

\paragraph*{Post-training.}
Our theory also helps train better language models. Suppose a model gets two questions wrong just as often. On one, it keeps giving the same wrong answer. On the other, its answers scatter. Which question should we use for post-training? Our spin-glass model suggests post-training on the first question. In Fig.~\ref{fig:phases}(c), the student's answers gather on the correct value in retrieval because its memory agrees with the reference on the last $k$ spins. If even one of those spins differs, the memory encodes a wrong answer. We call this an \emph{answer mismatch}. When the student retrieves that pattern, its answers tend to gather on the wrong value.

We test this on three language models, Qwen2.5-7B-Instruct and Qwen2.5-14B-Instruct~\cite{qwen2025}, and the T\"ulu~3 checkpoint of Llama~3.1~8B~\cite{lambert2024tulu}. For each model we select two equally large sets of questions with similar initial success rates, one with concentrated and one with scattered wrong answers. We then ask new questions that keep the key step of a training question but change its values. After two passes of post-training, the unhinted success rate on the new questions rises from $26\%$ to $34\%$ on average for concentrated wrong answers, but only to $29\%$ for scattered ones (Sec.~\ref{sec:answer}).

The paper is organized as follows. We present the experiments in Sec.~\ref{sec:experiments}, define the teacher--student Hopfield model and solve it with the replica method in Sec.~\ref{sec:model}, follow its phases along the hint in Sec.~\ref{sec:phases}, for the mean and for single questions, use the answer mismatch to select questions for post-training in Sec.~\ref{sec:answer}, and close with a discussion in Sec.~\ref{sec:discussion}.

\section{Hints in language models}\label{sec:experiments}

We illustrate the effect of hint length on Problem~3 of the 2026 International Mathematical Olympiad (IMO)~\cite{imo2026} and report results across the MATH test set~\cite{hendrycks2021}.

For a given model and question, we first sample responses without a hint ($L=0$). We then prefill the response with the first $L$ tokens of a correct solution and sample independent continuations (Fig.~\ref{fig:protocol}). We increase $L$ from one checkpoint to the next, usually stopping at punctuation marks or line breaks and always before the final answer (SM Sec.~\otherref{sm-sec:llm}).

For automatic scoring, we ask the model to mark its final answer, for example with the \LaTeX{} command \verb|\boxed|. The success rate at each $L$ is the fraction of responses with the correct final answer. Missing or unreadable answers count as wrong.

\subsection{One question along the hint}\label{sec:example}
In the IMO problem [Fig.~\ref{fig:example}(a)], two players each mark at most $n$ points on a stick, which is then cut at all marked points into pieces that the players claim in turn. The question asks for the largest total length $c$ that the first player can guarantee. The answer is $c=2^n/(2^{n+1}-1)$. To score the responses automatically, the prompt also asks for $c$ at $n=10$, which is $1024/2047$. We use Claude Haiku~4.5~\cite{anthropic2025haiku}, which was released on 15 October 2025. Since the problem was posed in July 2026, the model is unlikely to have seen it or its solution during training. Without a hint, Claude Haiku~4.5 cannot solve the problem: none of its responses is correct. The reference solution was written by the more powerful Claude Opus~5.5. It first gives $c$ for small $n$ and then proves the general formula. The hint $L_j$ is the solution up to the end of box~$j$ in Fig.~\ref{fig:example}(b). We sample 100 responses at each hint checkpoint, and measure the number of different answers and the success rate.

Instead of growing steadily with the hint, the success rate [teal bars in Fig.~\ref{fig:example}(c)] peaks at $L_4$ and collapses at $L_5$. It recovers only from $L_8$ on. The hints $L_1$ to $L_3$ add the rule that each player claims the longest remaining piece, followed by the values of $c$ for $n=1$ and $n=2$. The answers spread over more and more wrong values. The hint $L_4$ adds the value for~\mbox{$n=3$}. Here the answers gather and the success rate peaks. The correct responses follow a different route from the reference solution. Haiku extends the list to $n=4$ and $n=5$ and guesses the general formula without providing a rigorous proof [Fig.~\ref{fig:example}(e) and the sample response in SM Sec.~\otherref{sm-sec:llmimo}]. Opus proves the formula by deriving matching upper and lower bounds on $c$.

On an easier question, the model's own solution can be shorter than the reference and just as rigorous. For example, Qwen solves Problem~5 of the 2008 IMO by direct counting, whereas the reference solution uses a generating function (SM Sec.~\otherref{sm-sec:llmimo2008}). We return to the difficulty of a question relative to the model in Sec.~\ref{sec:window}.

At $L_5$, the reference solution begins the proof for general $n$ and Haiku's success rate drops from $94\%$ to $12\%$ [Fig.~\ref{fig:example}(c)]. The hint now expresses the first player's share as $(1+G)/2$, where $G$ is the difference between the total lengths claimed by the two players. Most responses assume that the stick is cut into equal pieces, a common guess even without a hint [Fig.~\ref{fig:example}(d,f)]. With ten marks per player, the first player would then claim 11 of the 21 pieces. This gives $11/21$, the most common wrong answer at $L_5$. By $L_6$ the answers scatter over 26 distinct values, up from five at $L_4$. The success rate stays low as hints $L_6$ and $L_7$ show how the second player can pair off pieces of equal length, leaving just one unpaired.

We interpret the drop as follows. The hint has steered Haiku away from extrapolating the pattern it recognized at $L_4$, but Haiku still lacks a crucial step in the proof. At $L_8$, the hint shows that two of the $2^{n+1}$ subsets of the first player's segments must have nearly equal total lengths. Haiku now follows the reference solution and the success rate recovers to $88\%$ [Fig.~\ref{fig:example}(g)].

In our proposed spin-glass model (Sec.~\ref{sec:phases}), the four stages in Fig.~\ref{fig:example}(d)--(g) correspond to glass, retrieval, glass again, and hint following. The sharp drop in accuracy occurs when extending a correct hint drives the student from retrieval back into the glass phase.

\subsection{The source of the hint and the temperature}\label{sec:controls}
The MATH problems come from American high school mathematics competitions. We test open-weight models, starting with the autoregressive Qwen2.5-7B-Instruct~\cite{qwen2025}.

Does it matter who wrote the solution? We compare hints from the MATH reference solution with hints from a correct response that Qwen generated on its own. Even on a problem Qwen rarely solves, one such response gives us a full sequence of hints. Since the two solutions differ in length, we plot the success rate against the hint fraction $r=L/L_{\max}$, where $L_{\max}$ is the length of the longest hint from each solution.

On Algebra~459 [Fig.~\ref{fig:llm}(a)], the success rate with reference hints peaks, drops sharply as wrong answers scatter, then partly recovers (circles). With Qwen's own hints it rises to nearly $100\%$ and stays there (squares).

Ballon et al.~\cite{ballon2026} found higher average accuracy with longer prefixes of a model's own trace. They required an immediate answer. We let the model continue reasoning.

To study the effect of temperature, we give the diffusion model LLaDA-8B-Instruct~\cite{nie2025llada} the same reference hints for Algebra~689 at three values of $T$ [Fig.~\ref{fig:llm}(b)]. Qwen writes from left to right. At each step, LLaDA predicts a token for every masked position after the hint and keeps only its most confident prediction. Yet under greedy decoding ($T=0$) and at $T=0.6$, we see the same rise, sharp drop, and recovery as with Qwen. At $T=1.5$, the peak disappears and the success rate barely falls.

To compare the rise and fall of the success rate across problems, we measure how much its total variation exceeds the absolute change between endpoints. Let $\hat p^x_j$ be the observed success rate on problem $x$ at checkpoint $j=0,\ldots,K^x-1$, with $j=0$ denoting the empty hint. We define the \emph{observed reversal per hint interval}, in percentage points, as
\begin{equation}
 R^x=\frac{100}{K^x-1}\left(\sum_{j=1}^{K^x-1}\bigl|\hat p^x_{j}-\hat p^x_{j-1}\bigr|-\bigl|\hat p^x_{K^x-1}-\hat p^x_{0}\bigr|\right).
 \label{eq:reversal}
\end{equation}
This reversal $R^x$ vanishes for any monotone curve.

We then compute $R^x$ on the MATH test set for Qwen, Llama (the T\"ulu~3 checkpoint of Llama~3.1~8B~\cite{lambert2024tulu}), and LLaDA. A problem qualifies if the model solves it at least once without a hint and we can match at least three distinct checkpoints between its solution and the reference. For each model, Fig.~\ref{fig:llm}(c) shows the mean reversal at the level with the most qualifying problems---Level~5 for Qwen, 4 for Llama, and 2 for LLaDA. SM Fig.~\otherref{sm-fig:llmlevels} shows all five levels for Llama and LLaDA. For all three models, the mean reversal is largest with reference hints at low temperature. Raising the temperature or taking hints from the model's own solution reduces it.

\section{A teacher--student Hopfield model}\label{sec:model}
To understand why a correct hint can first help and then hurt, we propose a new teacher--student variant of the Hopfield model. We compute the success rate analytically as a function of hint length. In Sec.~\ref{sec:phases} we show how the phase diagram explains the rise, sharp drop, and recovery observed in Sec.~\ref{sec:experiments}.

\subsection{Retrieval and crosstalk in the Hopfield model}\label{sec:hopfield}
The Hopfield model~\cite{hopfield1982} is a system of $N$ Ising spins $\bm\sigma\in\{-1,1\}^N$ that stores $P$ patterns $\bm\xi^\mu\in\{-1,1\}^N$, $\mu=1,\ldots,P$. A spin represents a token, a configuration $\bm\sigma$ a complete response, and a stored pattern $\bm\xi^\mu$ a solution. Let $m_\mu=\bm\xi^\mu\cdot\bm\sigma/N$ denote the overlap of the response with pattern $\bm\xi^\mu$. The Hopfield Hamiltonian $-(N/2)\sum_\mu m_\mu^2$ assigns low energy to configurations close to a stored pattern or its negative. For small $P/N$, the stored patterns lie in distinct valleys separated by energy barriers.

We sample responses from the Gibbs distribution at temperature $T=1/\beta$, the analogue of the sampling temperature of a language model. We speak of \emph{retrieval} when a typical response has an overlap of order one with a single stored pattern, say $\bm\xi^1$. The field on spin $i$ is then $\xi^1_i m_1+\sum_{\mu\neq1}\xi^\mu_i m_\mu$. The first term, the \emph{memory}, pulls the spin toward the retrieved pattern. The second, the \emph{crosstalk}, is the random field generated by the remaining $P-1$ patterns.

In the retrieval phase, the memory term is of order one. The remaining $P-1$ overlaps are typically of order $N^{-1/2}$ and enter the field with random signs. The resulting crosstalk is of order $\sqrt{P/N}$. Throughout the paper we use the standard scaling $P=\alpha N$. The \emph{storage load} $\alpha$ is the number of stored patterns per spin. At fixed $\alpha>0$, the memory and crosstalk terms remain of the same order as $N\to\infty$.

At low temperature the standard Hopfield model has a retrieval phase and a glass phase. Amit, Gutfreund, and Sompolinsky~\cite{amit1985,amit1985pra,amit1987} showed that over a range of loads the retrieval states remain locally stable even though the glass has lower free energy. Their replica-symmetric calculation gives \mbox{$0.051<\alpha<0.138$} at $T=0$. The model can thus store a pattern yet rarely retrieve it at equilibrium.

The key point is that even a small bias toward the stored pattern can flip the sign of the free-energy difference and make retrieval the equilibrium phase. In our model, a short hint provides just such a bias (Sec.~\ref{sec:setting}). Recall from Fig.~\ref{fig:example}(c) that Haiku's success rate rises from $0\%$ without a hint to $94\%$ with $L_4$.

\subsection{Teacher, student, prompt, and hint}\label{sec:setting}
Earlier work on teacher--student Hopfield models asks when a student can infer the teacher's pattern from examples~\cite{alemanno2023planted,theriault2024dense}. Here we ask how a hint from the teacher affects retrieval of a solution the student has already stored.

The teacher stores $P=\alpha N$ correct solutions as independent random patterns $\hat{\bm\xi}^\mu$. In each pattern, the first $N-k$ spins encode the reasoning and the last $k$ encode the final answer. We write $\mathcal K=\{N-k+1,\ldots,N\}$ for the answer positions and keep $k$ fixed as $N\to\infty$. The student represents the language model and stores a copy $\bm\xi^\mu$ of each pattern,
\begin{equation}
 \xi^\mu_i=\eta^\mu_i\,\hat\xi^\mu_i,\qquad
 \Prb(\eta^\mu_i=-1)=\begin{cases}\epsilon, & i\notin\mathcal K,\\ \epsilon_{\rm A}, & i\in\mathcal K,\end{cases}
 \label{eq:mismatch}
\end{equation}
independently for each $i$ and $\mu$. We call $\epsilon$ the reasoning mismatch and $\epsilon_{\rm A}$ the answer mismatch. Two solutions can differ in their reasoning and still give the same answer, as in Fig.~\ref{fig:example}. A mismatch in even one of the last $k$ spins, however, changes the answer.

We first set $\epsilon_{\rm A}=0$, so the student stores the correct answer to every question (see Sec.~\ref{sec:answer} for \mbox{$\epsilon_{\rm A}>0$}). We write $\rho=1-2\epsilon$ for the overlap of a copy with the teacher's solution. A matched student ($\epsilon=0$) stores the teacher's solutions exactly. Every reference hint is then a prefix of the student's stored solution.

Like an associative memory, a language model can store solutions to many problems in a single set of weights. The question in the prompt serves as a retrieval cue. In our model, the student's couplings are the same for all problems. We represent the question by an external field along the corresponding reference solution $\bm a$. Without loss of generality, we take $\bm a=\hat{\bm\xi}^1$. The Hopfield Hamiltonian of Sec.~\ref{sec:hopfield} becomes
\begin{equation}
 H(\bm\sigma)=-\frac1{2N}\sum_{\mu=1}^{P}\bigl(\bm\xi^\mu\cdot\bm\sigma\bigr)^2-h\,\bm a\cdot\bm\sigma .
 \label{eq:energy}
\end{equation}
The first term depends only on the overlaps with the student's stored patterns. The second, the \emph{question field}, biases each spin $\sigma_i$ toward $a_i$ without fixing its value. The field has the same strength $h$ at every site, regardless of hint length.

We model the difficulty of a problem by varying $h$. For easy problems, a strong field makes the correct answer likely even without a hint. For hard problems, the field alone is too weak to drive the student out of the glass phase.

A hint of length $L=rN$ fixes the first $L$ spins of the configuration to the reference, which corresponds to prefilling the start of the reference solution. We call $r$ the hint fraction. We split the configuration into the hint spins $\bm\sigma_H=(\sigma_1,\ldots,\sigma_L)$ and the $M=N-L$ free spins $\bm\sigma_F=(\sigma_{L+1},\ldots,\sigma_N)$. The hint sets $\bm\sigma_H=\bm a_H=(a_1,\ldots,a_L)$, and the student samples the free spins from its Gibbs distribution conditioned on the hint,
\begin{equation}
 \pi_M(\bm\sigma_F \mid \bm \sigma_H=\bm a_H) =\frac{e^{-\beta H(\bm a_H,\bm\sigma_F)}}{Z_M} ,
 \label{eq:gibbs}
\end{equation}
where $Z_M$ sums the numerator over all $\bm\sigma_F$.

The success rate is the probability that a sampled configuration ends with the answer of the reference,
\begin{equation}
 p(r)=\pi_M\bigl(\sigma_i=a_i\ \text{for all}\ i\in\mathcal K\bigr) .
 \label{eq:success}
\end{equation}
The question field acts directly on the answer spins. On hard problems the field is weak, so the success rate without a hint is low. The hint leaves the last $M=(1-r)N$ spins free. For any fixed $r<1$, $M$ grows with $N$ while $k$ stays fixed. Thus all $k$ answer spins remain free in the thermodynamic limit, and the hint affects them only through the couplings.

\subsection{Success rate and free energy}\label{sec:replica}
Using the replica method~\cite{parisi1979,mezard1987,amit1985,amit1987}, we now compute the success rate in the thermodynamic limit $N\to\infty$ at fixed $r$. In this limit $k/N\to0$, so the effect of the answer spins on the remaining spins vanishes. We first assume replica symmetry, meaning that all samples lie in a single pure state, and check its stability below. Under replica symmetry, the mean alignment of a free spin $i$ with the student's memory is $\langle\xi^1_i\sigma_i\rangle_M=\tanh\beta u_i$, where $\langle\cdot\rangle_M$ is the average over $\pi_M$. As in the Hopfield model~\cite{amit1987}, the field $u_i$ on spin $i$ is a sum of three terms. The first is the field of the memory, equal to its mean overlap with the sampled configurations, $m=N^{-1}\sum_{i=1}^N\xi^1_i\langle\sigma_i\rangle_M$, where the hint spins are fixed, $\langle\sigma_i\rangle_M=a_i$ for $i\leq L$. The second is the question field $h\eta_i$, where $\eta_i=\eta_i^1=a_i\xi_i^1$. It contributes $+h$ where the student's pattern agrees with the reference and $-h$ where they differ. The third is the crosstalk of the other memories, a Gaussian random field $\sqrt v\,z_i$ with variance $v$ and a standard normal variable $z_i$. We suppress the site index $i$ for simplicity. At the replica-symmetric saddle point we obtain (SM Sec.~\otherref{sm-sec:replica})
\begin{equation}
\begin{aligned}
 u&=m+h\eta+\sqrt v\,z,\\
 m&=r\rho+(1-r)\,\E\tanh\beta u,\\
 q&=r+(1-r)\,\E\tanh^2\beta u,\\
 v&=\frac{\alpha\,q}{(1-C)^2},\qquad C=\beta(1-q),\\
 \bar p&=\Bigl\{\E_z\tfrac12\bigl[1+\tanh\beta\bigl(m+h+\sqrt v\,z\bigr)\bigr]\Bigr\}^k ,
\end{aligned}
 \label{eq:rs}
\end{equation}
where expectations are over $\eta$ and $z$ for $m$ and $q$, and over $z$ alone for $\bar p$. The third equation determines the Edwards--Anderson parameter $q=N^{-1}\sum_{i=1}^N\langle\sigma_i\rangle_M^2$, a measure of how frozen the spins are. At fixed temperature, the susceptibility $C=\beta(1-q)$ of the free spins decreases as $q$ increases. For $r=0, \rho=1$ and $h=0$ the first three equations reduce to the classical case of Amit, Gutfreund, and Sompolinsky~\cite{amit1987}. The last equation is the mean success rate $\bar p$, which corresponds to the question-wise success rate~\eqref{eq:success} averaged over the patterns $\bm\xi$ and the mismatch $\bm\eta$. Under replica symmetry, the $k$ answer spins are independent, so $\bar p$ is a product of $k$ identical terms. A single question is then one realization of $\bm\xi$ and $\bm\eta$ (Sec.~\ref{sec:single}).

Equation~\eqref{eq:rs} has a simple interpretation. An answer spin is right when its field $m+h+\sqrt v\,z$ is positive, that is, when the signal $m+h$ beats the crosstalk. The success rate is therefore set by the signal-to-noise ratio $(m+h)/\sqrt v$, and the hint changes both $m$ and $v$. The crosstalk comes from the random overlaps of the configuration with the other memories, of variance $\alpha q$, and the free spins amplify it by the factor $1/(1-C)^2$, i.e., they respond to the crosstalk with the susceptibility $C$ and thereby enlarge these overlaps.

Equations~\eqref{eq:rs} can have several solutions. In the thermodynamic limit the Gibbs distribution concentrates on the one with the lowest free energy, because every other solution has a weight exponentially small in $N$. Fixing $q$ and $v$ by their equations at a given overlap $m$ leaves the replica-symmetric free energy per spin as a function of $m$ alone (SM Sec.~\otherref{sm-sec:replica}),
\begin{equation}
\begin{aligned}
 f(m)={}&-hr+\frac{m^2}2-r\rho m+\frac\alpha{2\beta}\Bigl[\ln(1-C)-\frac{\beta q}{1-C}\Bigr]\\
 &+\frac\beta2\,v\,(1-q)-\frac{1-r}\beta\,\E\ln2\cosh\beta u .
\end{aligned}
 \label{eq:fm}
\end{equation}
Its minima are the solutions of Eqs.~\eqref{eq:rs} that are stable against a change in $m$.

Replica symmetry is stable as long as the replicon eigenvalue~\cite{at1978},
\begin{equation}
 \lambda_{\rm AT}=1-\frac{\alpha\beta^2(1-r)\,\E\operatorname{sech}^4\beta u}{(1-C)^2},
 \label{eq:AT}
\end{equation}
is positive (SM Eq.~\othereqref{sm-eq:AT}); it vanishes on the de Almeida--Thouless line. It turns negative when many free spins respond strongly to a large crosstalk. There we use one step of replica-symmetry breaking (1RSB)~\cite{steffan1994}, which corrects the free energy and makes $\bar p$ an average over many pure states (SM Sec.~\otherref{sm-sec:replica}).

\section{Phases along the hint}\label{sec:phases}
\begin{figure*}[t]
\centering
\includegraphics[width=\textwidth]{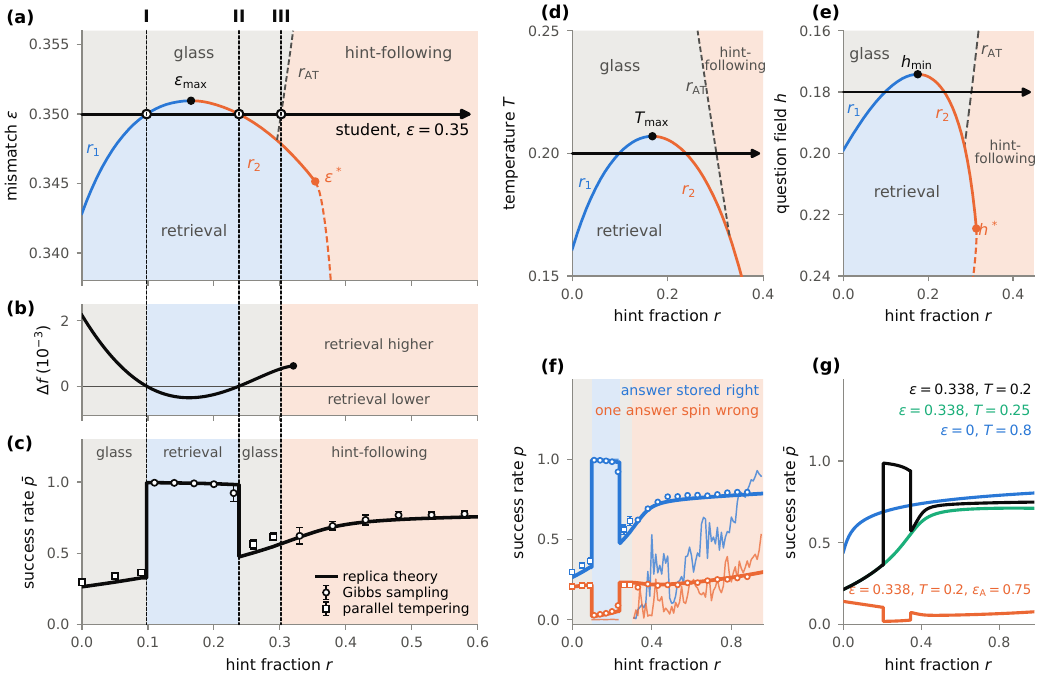}
\caption{Phase diagram and success rate of the student along the hint, for $\alpha=0.08$ and $k=3$. Panels (a)--(f) show one student, with $h=0.18$, $T=0.2$, and $\epsilon=0.35$ unless an axis varies them. Background colors mark the glass phase (gray), retrieval (blue), and the hint-following phase (peach). (a) Phase diagram in the hint fraction $r$ and the reasoning mismatch $\epsilon$. A growing hint moves a student along the arrow, through the transitions I at $r_1$, II at $r_2$, and III at $r_{\rm AT}$. The exit line $r_2$ ends at a critical point at $\epsilon^*$ and continues as a crossover (dashed orange). (b) Free energy of retrieval relative to the non-retrieval branch, $\Delta f=f_{\rm R}-f_{\rm NR}$, with $f_{\rm NR}$ from 1RSB for $r<r_{\rm AT}$ (SM Fig.~\otherref{sm-fig:rsb}). The line ends where the retrieval minimum disappears. (c) Mean success rate, with standard errors of the sampled points (SM Sec.~\otherref{sm-sec:mc}). (d) Phase diagram in $r$ and the temperature $T$. (e) Phase diagram in $r$ and the question field $h$, which grows downward; the exit line ends at a critical point at $h^*$. (f) Single questions (thin lines) and the mean success rate (thick lines), when the copy keeps the right answer (blue) and when it stores one answer spin wrong (orange, Sec.~\ref{sec:answer}). Circles are Gibbs sampling and squares parallel tempering of the mean. The two questions are selected; SM Fig.~\otherref{sm-fig:single} shows randomly drawn ones. Single questions are not drawn in the glass phase. (g) Mean success rate at a weaker question field, $h=0.12$, for a mismatched student (black), the same student heated (green), a matched student (blue), and the student of the black line when its copies store most answer spins wrong (orange, Sec.~\ref{sec:answer}).}
\label{fig:phases}
\end{figure*}

Figure~\ref{fig:phases} shows how extending a correct hint can first induce and then suppress retrieval in our teacher--student Hopfield model. We compute the phase diagram in panel~(a) using the replica solution of Sec.~\ref{sec:replica}. Along the horizontal arrow, the hint fraction $r$ increases while the reasoning mismatch stays fixed at $\epsilon=0.35$. The student starts in the glass phase, enters the retrieval dome at $r_1$ (transition~I), and returns to the glass at $r_2$ (transition~II). At $r_{\rm AT}$ it enters the hint-following phase (transition~III).

In Fig.~\ref{fig:phases}(c), the mean success rate starts low, jumps at $r_1$, drops sharply at $r_2$, and then recovers in part. Our model thus reproduces the full phenomenology observed for Claude Haiku in Fig.~\ref{fig:example}(c).

\subsection{The phases}\label{sec:branches}
The free energy $f(m)$ in Eq.~\eqref{eq:fm} can have two minima (SM Fig.~\otherref{sm-fig:fm}). The overlap $m$ with the student's memory is larger at the retrieval minimum (R) than at the non-retrieval minimum (NR). As the hint grows, these minima trace the R and NR branches of solutions to Eqs.~\eqref{eq:rs}. The student is in retrieval when R has the lower free energy of the two. When NR has the lower free energy, the student is in the glass phase if replica symmetry is broken, $\lambda_{\rm AT}<0$, and in the hint-following phase if it holds, $\lambda_{\rm AT}>0$. We distinguish the three phases by asking whether the free spins are governed by crosstalk, the student's own memory, or the hint.

\emph{Glass.} In the glass phase the free spins respond strongly to the crosstalk and amplify it. On an answer spin the noise $\sqrt v$ then exceeds the signal $m+h$, which keeps the success rate low. The crosstalk also creates many valleys that have little to do with the reference, and the Gibbs distribution spreads over them. As a result, samples for the same question fall into different valleys, and their answers scatter.

\emph{Retrieval.} The free spins are frozen in the valley of the student's memory and hardly respond to crosstalk. Samples from this valley follow the student's reasoning, which may differ from the teacher's. On an answer spin the signal is now several times as large as the noise. Nearly all samples give the same correct answer, even though the hint fixes none of the answer spins.

\emph{Hint-following.} In the hint-following phase the hint has fixed so many spins that only a single valley remains. Samples for the same question differ by fluctuations of individual spins within it. The signal on an answer spin now exceeds the noise by a smaller margin than in retrieval. The success rate recovers only in part because the student reads the hint through couplings built from its own memory. Even as $r\to1$, where the configuration becomes the reference, its overlap with this memory is only $\rho=1-2\epsilon$, and the signal tends to $\rho+h$ instead of the $1+h$ of a perfect retrieval (SM Sec.~\otherref{sm-sec:replica}).

\subsection{The transitions}\label{sec:retrieval}
In Fig.~\ref{fig:phases}(b) the free-energy difference $\Delta f=f_{\rm R}-f_{\rm NR}$ changes sign twice as the hint grows. To see why, we compute how much the free energy of each branch increases when we fix one more spin. On branch B, the mean cost of fixing $\sigma_i$ to its reference value $a_i$ is (SM Sec.~\otherref{sm-sec:ident})
\begin{equation}
 \frac{\partial f_{\rm B}}{\partial r}=-T\,\E\ln\pi_M(\sigma_i=a_i\mid{\rm B}),\qquad {\rm B}\in\{{\rm R},{\rm NR}\},
 \label{eq:cost}
\end{equation}
where $\pi_M(\sigma_i=a_i\mid{\rm B})$ is the probability that the student in branch B gives this value before the spin is fixed, and $\E$ averages over the hint spins. The cost is small for a hint spin that the branch already gives with high probability, and large for one that it gives with low probability. The hint therefore favors the branch that predicts it better on average.

\emph{(I) glass $\to$ retrieval.} Without a hint the glass phase has the lower free energy, but only by a small margin [Fig.~\ref{fig:phases}(b)]. In the glass phase the free spins have only a small overlap with the reference, so they disagree with nearly half of the hint spins. In the retrieval phase the free spins follow the student's memory, which differs from the reference only at a fraction $\epsilon$ of the spins, so they disagree with the hint only at these mismatched spins. Since $\epsilon<1/2$, a hint spin costs the retrieval phase less on average [SM Fig.~\otherref{sm-fig:rsb}(b)], and $\Delta f$ falls as the hint grows until it changes sign at $r_1$. At this first-order transition the student switches from branch NR to branch R, and the success rate jumps [Fig.~\ref{fig:phases}(c)], although all $k$ answer spins remain free. We compute $r_1$ with the 1RSB free energy of branch NR, because replica symmetry is broken on this branch. The replica-symmetric $f(m)$ of Eq.~\eqref{eq:fm} underestimates the free energy of the glass and would place the transition at a longer hint [SM Fig.~\otherref{sm-fig:rsb}(a)].

\emph{(II) retrieval $\to$ glass.} On branch R the free spins remain closely aligned with the stored pattern. At a site $i$ where this pattern differs from the reference, the probability that $\sigma_i=a_i$ is small. Fixing the spin to $a_i$ is therefore costly [Eq.~\eqref{eq:cost}]. On branch NR a mismatch costs less. As the hint grows, the free spins on this branch increasingly align with the reference. The mean cost of fixing one more spin thus decreases faster on NR than on R [SM Fig.~\otherref{sm-fig:rsb}(b)]. Once this cost is lower on NR, $\Delta f$ begins to rise. At $r_2$ it changes sign again, marking a second first-order transition back to the glass phase. The signal on the answer spins weakens, the noise grows, and the success rate drops sharply. The stored answer is still correct, but the student no longer retrieves it.

\emph{(III) glass $\to$ hint-following.} After the drop, the student stays on NR. As the hint fixes more spins, fewer free spins are left to amplify the crosstalk; the noise shrinks, and the valleys merge until a single one is left at $r_{\rm AT}$, where $\lambda_{\rm AT}=0$. Unlike the first two transitions, this one is continuous, and the success rate recovers gradually instead of jumping.

\subsection{Reasoning mismatch, temperature and question field}\label{sec:window}
For the parameters of Fig.~\ref{fig:phases}(a), the success rate exhibits both a sharp rise and a sharp drop only in a narrow range of reasoning mismatches, $\epsilon^*<\epsilon<\epsilon_{\max}$. As $\epsilon$ increases, more of the spins fixed by the hint differ from their stored values. At the same time, the component $h\rho=h(1-2\epsilon)$ of the question field along the stored pattern decreases. Both effects raise $\Delta f$. For $\epsilon>\epsilon_{\max}$, no hint length induces retrieval. At the lower end of the interval, the transition line $r_2$ terminates at a critical point. For $\epsilon<\epsilon^*$, the sharp drop gives way to a smooth crossover (SM Fig.~\otherref{sm-fig:success}).

For a matched student ($\epsilon=0$), the drop disappears altogether. Every hint is then a prefix of the stored solution. This corresponds to using hints from a correct response of the language model itself [Fig.~\ref{fig:llm}(a)]. The blue curve in Fig.~\ref{fig:phases}(g) shows the matched case at high temperature. Without a hint the overlap with the stored pattern is less than one. Both the overlap and the success rate increase smoothly with hint length.

Heating favors NR, because in retrieval the free spins are confined to the valley of the memory, so retrieval has the lower entropy. As the temperature grows, $r_1$ moves to longer hints and $r_2$ to shorter ones until the two meet at $T_{\max}$, above which the student never retrieves [Fig.~\ref{fig:phases}(d)]. This shift obeys a Clausius--Clapeyron equation~\cite{callen1985} in which the hint fraction plays the role of pressure (SM Sec.~\otherref{sm-sec:regimes}). We can see the consequence in Fig.~\ref{fig:phases}(g): the success rate of a cold student jumps and drops (black line), while that of the same student heated above its $T_{\max}$ rises without a peak (green line).

Finally, the question field sets how hard the question is. It points to the reference, which agrees with the memory at most spins, and a stronger field therefore favors retrieval [Fig.~\ref{fig:phases}(e)]. Below $h_{\min}$ the question is too hard, and the student does not retrieve its memory, no matter how long the hint is. Just above $h_{\min}$ the success rate rises sharply at $r_1$ and drops sharply at $r_2$. For a still easier question $r_1$ reaches zero; the student then retrieves its memory without a hint, and only the drop remains, which becomes gradual beyond $h^*$. The sharp rise and the sharp drop thus appear together only for questions that are neither too easy nor too hard for the student.

\subsection{Fluctuations across questions}\label{sec:single}
Figure~\ref{fig:example} shows the success rate on a single problem, whereas Fig.~\ref{fig:phases}(c) shows the mean over problems. The mean can hide large differences between questions, even as $N\to\infty$. The order parameters $m(r)$ and $v(r)$ are self-averaging. The success rate $p(r)$ need not be, since the number $k$ of answer spins stays fixed. In a replica-symmetric phase, Eq.~\eqref{eq:success} gives (SM Sec.~\otherref{sm-sec:conc})
\begin{equation}
 p(r)=\prod_{i\in\mathcal K}\frac{1+\tanh\beta\bigl[h+\eta_i\,m(r)+\sqrt{v(r)}\,z_i(r)\bigr]}2 ,
 \label{eq:single}
\end{equation}
where $\eta_i=1$ if the student stores answer spin $i$ correctly and $-1$ otherwise. For $\epsilon_{\rm A}=0$, all $\eta_i=1$. All questions undergo the same transitions at the same hint fractions, and only the crosstalk $\sqrt{v(r)}\,z_i(r)$ varies across questions.

Figure~\ref{fig:phases}(f) compares $p(r)$ for one question (thin blue curve) with the mean $\bar p(r)$ (thick blue curve). The two curves nearly coincide at the peak. In retrieval, $m+h$ is large compared with both $\sqrt v$ and $T$, and all $k$ factors in Eq.~\eqref{eq:single} are close to one for nearly every question. In the hint-following phase the signal and noise are comparable. The mean recovers smoothly, but on individual questions the success rate can rise and drop several times (SM Fig.~\otherref{sm-fig:single}).

In the glass phase we plot only the mean. Fixing one more spin redistributes the Gibbs weight among valleys. Although $r$ changes by only $1/N$, our 1RSB calculation predicts that the mean squared change in $p$ remains positive as $N\to\infty$ (SM Sec.~\otherref{sm-sec:chaos}). This sensitivity is reminiscent of spin-glass chaos~\cite{bray1987chaos}.

\section{Answer mismatch and post-training}\label{sec:answer}

A hint can make the student reliably retrieve its own solution, even when that solution is wrong. At the onset of retrieval, the answers concentrate on the value the student has stored. In Sec.~\ref{sec:phases} we assumed that this value was correct, so the success rate rose. If the stored answer is wrong, the success rate instead drops [Fig.~\ref{fig:phases}(f)].

This leads to a post-training strategy. Among problems with similar error rates, we train on those for which the model repeatedly gives the same wrong answer, since our theory suggests that this is indeed the answer it has stored. We expect smaller gains in accuracy when the wrong answers scatter, since, as we saw in Sec.~\ref{sec:retrieval}, the model may have stored the correct answer but failed to retrieve it. We further ask whether the advantage extends to \emph{new problems} that require the same reasoning step and find that it does for all three language models.

In Sec.~\ref{sec:phases}, reasoning mismatch alone sufficed to explain the drop in the success rate at $r_2$, where retrieval ends. To explain a drop at $r_1$, where retrieval begins, we need to allow for answer mismatch as well. Each of the $k$ answer spins now differs from its reference value with probability $\epsilon_{\rm A}>0$ [Eq.~\eqref{eq:mismatch}]. Since $k$ stays fixed as $N\to\infty$, this change leaves the order parameters in Eqs.~\eqref{eq:rs} and the phase diagram unchanged. On a wrongly stored answer spin the memory pulls against the reference, $\eta_i=-1$ in Eq.~\eqref{eq:single}, so the field toward the reference value is $h-m+\sqrt v\,z$ instead of $h+m+\sqrt v\,z$.

Suppose the student stores one of the three answer spins incorrectly. At $r_1$ the mean success rate then drops to nearly zero [orange curve in Fig.~\ref{fig:phases}(f)]. If the student stores all three correctly, the mean success rate jumps to nearly one (blue). At $r_2$ the orange curve rises and the blue curve drops, narrowing the gap. We see the same drop at $r_1$ and partial recovery at $r_2$ when we average over all questions at $\epsilon_{\rm A}=0.75$ [orange curve in Fig.~\ref{fig:phases}(g)].

The success rate alone cannot tell us whether the student failed to retrieve the right answer or retrieved a wrong one. A hint can help the student retrieve a solution. Correcting an error in the stored solution requires changing the couplings.

To select questions for post-training, we sample many responses to each question in the MATH training set and count how often each wrong answer occurs. We select a question for the \emph{concentrated} set if the model gives the correct answer in at most $20\%$ of its responses and the same wrong answer in at least $50\%$. For comparison, we construct a \emph{scattered} set of the same size by selecting questions for which no single wrong answer accounts for more than $25\%$ of the model's responses. We match each question in the scattered set to a question in the concentrated set with a similar initial success rate. We use two procedures to select questions for the \emph{concentrated} and \emph{scattered} sets. In the first, we apply the above criteria to responses sampled without a hint. In the second, we sample responses at different hint lengths, using hints from one of the model's own correct solutions, as in Sec.~\ref{sec:controls}. We select a question for the \emph{concentrated} set if its wrong answers concentrate at any hint length, and for the \emph{scattered} set if they scatter at some hint length but never concentrate.  We then post-train a separate copy of the model on each set. For each selected question, we pair correct and incorrect responses and use direct preference optimization~\cite{rafailov2023} to favor the correct response in each pair. In both experiments, the training prompt consists of the question alone, without a hint (SM Sec.~\otherref{sm-sec:llmpost}).

A model could memorize the correct answer to a training problem but still make the same reasoning mistake on a new one. We therefore test each model on new problems that require the reasoning step it originally got wrong. We change the setting and the numbers so that the correct answer is different. The two versions of each model, one trained on the concentrated questions and one on the scattered questions, receive the same amount of post-training and take the same test. Half of the new questions are related to each set, with nearly the same initial success rates (Table~\ref{tab:posttrain}).

For all three models, post-training on the concentrated set yields a higher success rate on new questions than post-training on the scattered set (Table~\ref{tab:posttrain}). This holds after two and four passes, whether the training questions are selected with or without a hint. For example, when questions are selected with a hint, two passes over the concentrated set raise the success rate of Qwen2.5-7B from $24\%$ to $34\%$, compared with only $26\%$ for the scattered set. The gap is smaller for Llama. The difference comes from new questions on which the model repeatedly gives the same wrong answer. Training on the concentrated set makes this answer less frequent, and more so than training on the scattered set (SM Sec.~\otherref{sm-sec:llmpost}).

In our spin-glass model, the solutions to different problems are independent random patterns. The model thus suggests which problems to use for post-training, but does not explain why training on one problem should help solve another. In a language model, a recurring wrong answer may result from a systematic error in reasoning. The same error may occur in the solution of many related problems and lead to a different wrong answer in each. Correcting it on one problem may therefore improve performance on the others. Remarkably, in practice we can select problems for post-training without knowing which step of the reasoning is wrong.

\begin{table}[t]
\caption{Success rate (\%) on new questions, asked without a hint, after $n$ passes of post-training on MATH training questions whose wrong answers scatter or concentrate. Training questions are selected without a hint in the upper half and with a hint in the lower half. In each half, both post-trained versions of a model start from the same model, $n=0$, and take the same test.}
\label{tab:posttrain}
\begin{ruledtabular}
\begin{tabular}{llcccc}
Model & Wrong answers & $n=0$ & 1 & 2 & 4\\
\hline
\multicolumn{6}{l}{\emph{Selected without a hint}}\\
Qwen2.5-7B- & Scattered & \multirow{2}{*}{25.9} & 25.6 & 29.1 & 31.5\\
Instruct & Concentrated & & 27.3 & 31.2 & 35.9\\[2pt]
Qwen2.5-14B- & Scattered & \multirow{2}{*}{26.6} & 28.1 & 28.0 & 31.9\\
Instruct & Concentrated & & 29.0 & 34.8 & 37.7\\[2pt]
Llama~3.1~8B & Scattered & \multirow{2}{*}{26.4} & 26.3 & 27.2 & 29.4\\
(T\"ulu~3) & Concentrated & & 32.4 & 33.3 & 33.4\\
\hline
\multicolumn{6}{l}{\emph{Selected at a hint}}\\
Qwen2.5-7B- & Scattered & \multirow{2}{*}{23.9} & 26.3 & 26.2 & 26.5\\
Instruct & Concentrated & & 29.0 & 34.0 & 32.5\\[2pt]
Qwen2.5-14B- & Scattered & \multirow{2}{*}{29.5} & 36.1 & 38.8 & 35.1\\
Instruct & Concentrated & & 36.1 & 40.1 & 38.2\\[2pt]
Llama~3.1~8B & Scattered & \multirow{2}{*}{24.5} & 26.1 & 26.0 & 25.3\\
(T\"ulu~3) & Concentrated & & 30.3 & 30.1 & 32.1\\
\end{tabular}
\end{ruledtabular}
\end{table}

\section{Discussion}\label{sec:discussion}
In the stick problem of Fig.~\ref{fig:example}, the success rate of Claude Haiku drops from $94\%$ to $12\%$ when the hint introduces the score difference $G$. It is tempting to conclude that this is the step that gives Haiku trouble.

Indeed, if we confine the reasoning mismatch to one segment of the solution, the success rate begins to drop as the hint enters that segment (SM Sec.~\otherref{sm-sec:block}). But a sharp drop can also have a purely collective origin. In Fig.~\ref{fig:phases}(c), the mean success rate drops abruptly at a well-defined hint fraction $r_2$, even though all reasoning spins are statistically equivalent (they could be read in reverse, say). The drop marks a first-order transition out of retrieval.

The success rate can drop just as sharply at the \emph{onset} of retrieval [Fig.~\ref{fig:phases}(f)]. To tell the two cases apart, we can look at the distribution of answers. When the student stops retrieving a correct solution, the answers scatter. When it begins to retrieve a wrong solution, the answers concentrate on the stored one.

This distinction suggests a sharper criterion for selecting problems for post-training than the success rate alone~\cite{ramesh2026frontier,foster2025lilo,yu2025dapo}. Among problems that a language model gets wrong equally often, it should be trained on those for which it repeatedly gives the \emph{same wrong answer}. As we saw in Sec.~\ref{sec:answer}, the advantage of this choice carries over to new problems.

On a new problem, however, the same mistake will generally give a \emph{different} wrong answer. In constructing the test problems we identified the faulty step in each calculation and changed the numbers and the setting. We could then work out which answer the model would give if it repeated the mistake. On the new problems with concentrated wrong answers, this particular answer accounted for $42$--$52\%$ of the responses, depending on the model and the selection procedure. After two passes over the concentrated set, the fraction dropped to $23$--$36\%$ (SM Sec.~\otherref{sm-sec:llmpost}).

What our theory cannot tell us is where in reasoning the error occurred. In Eq.~\eqref{eq:mismatch} the probability of an error on an answer spin is independent of the reasoning spins. The theory also does not explain why correcting a mistake on one problem should help with another. The training and test problems share a reasoning step but our model treats the solutions as independent random patterns.

One way to model such a common step is to let the two patterns share a feature, perhaps as in the random-features Hopfield model~\cite{negri2023features} which can retrieve new combinations of familiar features~\cite{kalaj2025generalize}. The key challenge for a theory of reasoning is to predict when a student can combine steps learned from different problems to solve a new one.

\bibliography{references}
\end{document}

\onecolumngrid
\setcounter{secnumdepth}{3}
\setcounter{tocdepth}{2}
\renewcommand{\thesection}{S\arabic{section}}
\renewcommand{\theequation}{S\arabic{equation}}
\renewcommand{\thefigure}{S\arabic{figure}}
\renewcommand{\thetable}{S\arabic{table}}
\renewcommand{\theHsection}{supp.\arabic{section}}
\renewcommand{\theHequation}{supp.\arabic{equation}}
\renewcommand{\theHfigure}{supp.\arabic{figure}}
\renewcommand{\theHtable}{supp.\arabic{table}}
\fontsize{11}{13.2}\selectfont
\begin{center}
{\large\bfseries Supplemental Material for\\[3pt]
Statistical Mechanics of Guided Reasoning}
\end{center}
\medskip
This supplement gives the derivations and the data behind the main text. Section~\ref{sec:scales} defines the model and the notation. Section~\ref{sec:ident} derives the cost of a hint spin [main-text Eq.~\othereqref{main-eq:cost}], and Sec.~\ref{sec:replica} develops the replica theory (RS and 1RSB) with the hint. Section~\ref{sec:phases} gives the phases along the hint and their dependence on the mismatch, the storage load, the temperature, and the question field. Section~\ref{sec:pairs} derives the theory of single questions, and Sec.~\ref{sec:mc} discusses the tests by Gibbs sampling. 
Section~\ref{sec:block} treats a student whose reasoning mismatch lies in one segment of the solution, and
Section~\ref{sec:llm} shows detailed settings and results of the LLM experiments.

\tableofcontents

\section{Setting and notation}\label{sec:scales}

\subsection{Teacher, student, question, hint, and answer}
We first restate the setting of the main-text. A configuration $\bm\sigma\in\{-1,1\}^N$ of $N$ spins stands for a response of the language model (Table~\ref{tab:dictionary}). The teacher stores $P=\alpha N$ independent random patterns $\hbxi^\mu\in\{-1,1\}^N$, and the student stores a copy $\bxi^\mu$ of each as
\begin{equation}
 \xi^\mu_i=\eta^\mu_i\hat\xi^\mu_i,\qquad
 \Prb(\eta^\mu_i=-1)=\begin{cases}\epsilon, & i\notin\mathcal K,\\ \epsilon_{\rm A}, & i\in\mathcal K,\end{cases}
 \label{eq:mismatchS}
\end{equation}
independently for each $i$ and $\mu$, where $\mathcal K=\{N-k+1,\ldots,N\}$ is the set of the $k$ answer spins, with $k$ finite. We call $\epsilon<1/2$ the reasoning mismatch and $\epsilon_{\rm A}$ the answer mismatch. Except in Sec.~\ref{sec:answermis}, we take $\epsilon_{\rm A}=0$, so that every copy has the same answer as the teacher's solution, so that the copies differ only in their reasoning. We write $\rho=1-2\epsilon$ for the overlap of a copy with the teacher's pattern. A question asks for one stored solution, the reference. Without loss of generality, we take $\bm a=\hbxi^1$. For this pattern, we write $\eta_i=\eta^1_i=a_i\xi^1_i$, so $\eta_i=-1$ exactly where the student's memory differs from the reference. The question enters the energy of the student as an external  field of strength $h$ toward the reference,
\begin{equation}
 H(\bm\sigma)=-\frac1{2N}\sum_{\mu=1}^{P}\bigl(\bxi^\mu\cdot\bm\sigma\bigr)^2-h\,\bm a\cdot\bm\sigma .
 \label{eq:Hq}
\end{equation}

A hint of length $L=rN$ fixes the first $L$ spins of the configuration to the reference. We split the configuration into the hint spins $\bm\sigma_H=(\sigma_1,\ldots,\sigma_L)$ and the $M=N-L$ free spins $\bm\sigma_F=(\sigma_{L+1},\ldots,\sigma_N)$. The student samples the free spins from its Gibbs distribution at temperature $T=1/\beta$, conditioned on the hint,
\begin{equation}
\pi_M(\bm\sigma_F)=\pi_M(\bm\sigma_F\mid\bm\sigma_H=\bm a_H)=\frac{e^{-\beta H(\bm a_H,\bm\sigma_F)}}{Z_M} ,
 \label{eq:gibbsq}
\end{equation}
where $Z_M$ sums the numerator over all $\bm\sigma_F$, and we write $\langle\,\cdot\,\rangle_M$ for the average over $\pi_M$. The success rate is the probability that the answer spins of a sampled configuration agree with the reference, i.e.,  $p(r)=\pi_M(\sigma_i=a_i\ \text{for all}\ i\in\mathcal K)$.

We take $N\to\infty$ at fixed $\alpha$, $\epsilon$, $h$, $T$, $r$, and $k$, and the limits $T\to0$ and $r\to1$ afterwards.

\subsection{Dictionary and notation}
Table~\ref{tab:dictionary} collects the correspondence between the spin glass model and an LLM used in the main text.  Table~\ref{tab:notation} lists the symbols used in the main text and in Secs.~\ref{sec:scales}--\ref{sec:mc}.

\begin{table}[ht]
\caption{Spin model and language model.}
\label{tab:dictionary}
\begin{ruledtabular}
\begin{tabular}{p{0.36\textwidth}p{0.56\textwidth}}
Spin model & Language model\\
\hline
configuration $\bm\sigma$ & sampled response, reasoning and final answer\\
student's couplings & weights, what the model has learned\\
student's pattern $\bxi^\mu$ & a solution the model has learned, along its own route\\
reference $\bm a=\hbxi^1$ & reference solution of the benchmark\\
reasoning mismatch $\epsilon$ & the model's own route differs from the reference\\
answer mismatch $\epsilon_{\rm A}$ & the model has learned a wrong answer\\
question field $h\,\bm a\cdot\bm\sigma$ & question in the prompt\\
field strength $h$ & difficulty of the question; a weak field is a hard question\\
hint, first $L=rN$ spins fixed to $\bm a$ & prefilled prefix of the reference solution, $r=L/L_{\max}$\\
matched student, $\epsilon=0$ & hint cut from the model's own correct response\\
answer spins $\mathcal K$ & final answer\\
success rate $p(r)$ & fraction of responses with the correct final answer\\
one realization of $\bxi$ and $\bm\eta$ & one question\\
glass & answers scatter over many values\\
retrieval phase & responses follow the model's own route\\
hint-following phase & responses follow the hint\\
\end{tabular}
\end{ruledtabular}
\end{table}

\begin{table}[ht]
\caption{Notation.}
\label{tab:notation}
\begin{ruledtabular}
\begin{tabular}{ll}
Symbol & Meaning\\
\hline
$N$, $P=\alpha N$ & number of spins and of stored patterns\\
$\hbxi^\mu$, $\bxi^\mu$ & patterns of the teacher and of the student\\
$\epsilon$ & reasoning mismatch, the probability that a spin of a copy outside the answer differs\\
$\epsilon_{\rm A}$ & answer mismatch, the same probability for an answer spin\\
$\rho=1-2\epsilon$ & overlap of a student pattern with the teacher's\\
$\bm a=\hbxi^1$ & reference, the solution that the question asks for\\
$\eta_i=a_i\xi^1_i$ & $+1$ where the student's memory agrees with the reference, $-1$ where it differs\\
$h$ & strength of the question field toward the reference\\
$T=1/\beta$ & temperature of the student\\
$L=rN$ & number of hint spins, hint fraction $r$\\
$M=N-L$ & number of free spins\\
$\pi_M$, $Z_M$, $\langle\,\cdot\,\rangle_M$ & Gibbs distribution given the hint, its partition function, its average\\
$\mathcal K$, $k$ & answer spins and their number\\
$p(r)$, $\bar p(r)$ & success rate of one question, and its mean over $\bm\xi$ and $\bm\eta$\\
$s_M=-\ln\pi_M(\sigma_{L+1}=a_{L+1})$ & surprisal of the next hint spin, in nats\\
$s_\gamma$ & mean surprisal of a branch $\gamma$ at a hint spin\\
$f_\gamma=-(T/N)\ln Z_M(\gamma)$ & free energy per spin of a branch\\
$f(m)$ & free energy per spin at overlap $m$, main-text Eq.~\othereqref{main-eq:fm}\\
R, NR & retrieval branch and non-retrieval branch\\
$\Delta f=f_{\rm R}-f_{\rm NR}$ & free-energy difference between the branches\\
$\tau_i=\xi^1_i\sigma_i$ & spin measured along the student's memory of the reference\\
$m$ & overlap $N^{-1}\sum_i\xi^1_i\langle\sigma_i\rangle_M$ with the student's memory of the reference\\
$q$ & Edwards--Anderson parameter $N^{-1}\sum_i\langle\sigma_i\rangle_M^2$\\
$C=\beta(1-q)$ & susceptibility\\
$v=\alpha q/(1-C)^2$ & variance of the crosstalk\\
$u=m+h\eta+\sqrt v\,z$ & field on a free spin along the student's memory, $z$ a standard normal variable\\
$m_f$, $q_f$ & averages of $\tanh\beta u$ and $\tanh^2\beta u$, overlap and Edwards--Anderson parameter of the free spins\\
$\lambda_{\rm AT}$ & replicon eigenvalue, positive where replica symmetry is stable\\
$q_0$, $q_1$, $x$ & 1RSB overlaps between and inside pure states, and the breakpoint\\
$w_\gamma$ & Gibbs weight of a pure state $\gamma$\\
$r_1$, $r_2$, $r_{\rm AT}$ & hint fractions of the transitions I, II, and III\\
$\epsilon^*$, $h^*$ & mismatch and question field at which the line $r_2$ ends\\
$\epsilon_{\max}$, $T_{\max}$, $h_{\min}$ & limits beyond which the student retrieves at no hint fraction\\
$D$ & diffusion coefficient of the crosstalk of an answer spin along $r$\\
\end{tabular}
\end{ruledtabular}
\end{table}

\section{Cost of a hint spin}\label{sec:ident}
We derive main-text Eq.~\othereqref{main-eq:cost}, which shows the cost of introducing one more hint spin. With $M$ free spins, the next hint spin is $\sigma_{L+1}$, and fixing it leaves $M-1$ free spins. Before it is fixed, the student gives it the reference value with probability $\pi_M(\sigma_{L+1}=a_{L+1})$, and its surprisal~\cite{tribus1961} is
\begin{equation}
 s_M=-\ln\pi_M(\sigma_{L+1}=a_{L+1})=\ln\frac{Z_M}{Z_{M-1}} .
 \label{eq:surp}
\end{equation}
The second equality follows from the following proposition, with $S$ the set of all configurations.
\begin{proposition}[Cost of a hint spin]\label{prop:cost}
For every set $S\subseteq\{-1,1\}^N$ of configurations, such as a branch or a pure state, let
\begin{equation}
 Z_M(S)=\sum_{\bm\sigma_F:\ (\bm a_H,\bm\sigma_F)\in S}e^{-\beta H(\bm a_H,\bm\sigma_F)}
\end{equation}
be the partition function of Eq.~\eqref{eq:gibbsq} restricted to $S$, so that $Z_M(\{-1,1\}^N)=Z_M$. If $Z_M(S)>0$, then
\begin{equation}
 \frac{Z_{M-1}(S)}{Z_M(S)}=\pi_M\bigl(\sigma_{L+1}=a_{L+1}\bigm| S\bigr).
 \label{eq:costratio}
\end{equation}
\end{proposition}
\begin{proof}
With $\mathds{1}_S$ the indicator of $S$, the definition of a conditional probability and Eq.~\eqref{eq:gibbsq} give
\begin{equation*}
 \pi_M\bigl(\sigma_{L+1}=a_{L+1}\bigm| S\bigr)=\frac{\sum_{\bm\sigma_F}\delta_{\sigma_{L+1},a_{L+1}}\mathds{1}_S(\bm a_H,\bm\sigma_F)\,e^{-\beta H(\bm a_H,\bm\sigma_F)}}{\sum_{\bm\sigma_F}\mathds{1}_S(\bm a_H,\bm\sigma_F)\,e^{-\beta H(\bm a_H,\bm\sigma_F)}} ,
\end{equation*}
where $Z_M$ has cancelled. The denominator is $Z_M(S)$. In the numerator the sum over $\sigma_{L+1}$ keeps only $\sigma_{L+1}=a_{L+1}$, which leaves the sum over the other $M-1$ free spins with the first $L+1$ spins fixed to $\bm a$, that is $Z_{M-1}(S)$.
\end{proof}
Proposition~\ref{prop:cost} holds for every $N$, $P$, and $T>0$, without any limit or replica assumption. By Eq.~\eqref{eq:costratio}, each hint spin raises the free energy of every set $S$ by $T$ times the surprisal of the student inside $S$,
\begin{equation}
 -T\ln Z_{M-1}(S)=-T\ln Z_M(S)+T\,s_M^S,\qquad s_M^S=-\ln\pi_M\bigl(\sigma_{L+1}=a_{L+1}\bigm| S\bigr).
\end{equation}

We apply this to the two branches of the main text, R and NR, which belong to the two minima of the free energy per spin at overlap $m$, $f(m)$ of main-text Eq.~\othereqref{main-eq:fm} (Fig.~\ref{fig:fm}). The two minima are separated by a maximum of $f(m)$, and a branch $\gamma$ is the set of configurations on one side of it, with $m$ larger than at the maximum for R and smaller for NR. Its free energy per spin is $f_\gamma=-(T/N)\ln Z_M(\gamma)$. In a replica-symmetric phase a branch is a single pure state, while in the glass phase it is the union of many pure states. One more hint spin raises $r$ by $1/N$ and, by Eq.~\eqref{eq:costratio}, raises $f_\gamma$ by $T s_M^\gamma/N$. As $N\to\infty$ this gives
\begin{equation}
 \frac{df_\gamma}{dr}=T\,s_\gamma,\qquad s_\gamma=-\E\ln\pi_M(\sigma_i=a_i\mid\gamma) ,
 \label{eq:cost}
\end{equation}
where $\E$ averages over the hint spins near $i=rN$. This is main-text Eq.~\othereqref{main-eq:cost}, which also follows directly from the replica free energies of the two branches (Sec.~\ref{sec:replica}). Integrating,
\begin{equation}
 f_\gamma(r)-f_{\gamma'}(r)=f_\gamma(0)-f_{\gamma'}(0)+T\!\int_0^r\!\bigl(s_\gamma-s_{\gamma'}\bigr)\,dr' ,
 \label{eq:intcost}
\end{equation}
so the branch with the smaller surprisal gains on the other as the hint grows.

\section{Replica theory with a hint and a question field}\label{sec:replica}
In this section we compute the free energy and the mean surprisal of each branch. We start from replica symmetry and break it in one step where it is unstable.

\subsection{Replica-symmetric free energy}
We compute the free energy using the replica method~\cite{parisi1979,mezard1987,amit1985,amit1987}, in which the hint spins are the only new ingredient compared with the Hopfield model~\cite{amit1985,amit1987}. In short, we first write the energy relative to the student's memory, then average over the patterns, decouple the spins, and finally take the limit of zero replicas.

\emph{Spins along the memory.} The hint and the question field point along $\bm a$, which has a finite overlap only with one memory of the student, $\bxi^1$. We therefore measure every spin along this memory,
\begin{equation}
 \tau_i=\xi^1_i\sigma_i ,
 \label{eq:tau}
\end{equation}
so that $\tau_i=1$ where the configuration follows the memory. A hint spin has $\sigma_i=a_i$ and thus $\tau_i=\xi^1_ia_i=\eta_i$, and the question field becomes $h\,\bm a\cdot\bm\sigma=h\sum_i\eta_i\tau_i$. We also write $\zeta^\mu_i=\xi^1_i\xi^\mu_i$ for the other memories, $\mu\ge2$, which are again independent random signs. The energy~\eqref{eq:Hq} then reads
\begin{equation}
 -\beta H=\frac\beta{2N}\Bigl(\sum_i\tau_i\Bigr)^2+\frac\beta{2N}\sum_{\mu\ge2}\Bigl(\sum_i\zeta^\mu_i\tau_i\Bigr)^2+\beta h\sum_i\eta_i\tau_i ,
 \label{eq:Htau}
\end{equation}
where the sums run over all spins, with $\tau_i=\eta_i$ on the hint spins $i\le L$. The three terms are the student's memory of the reference, the other memories, and the question field. We take $n$ replicas $\bm\tau^b$, $b=1,\ldots,n$, of the configuration, which share the hint spins and could differ for the free spins, and average over the patterns and the mismatch,
\begin{equation}
 \E Z_M^n=\E\sum_{\bm\tau^1_F,\ldots,\bm\tau^n_F}\exp\Bigl[-\beta\sum_{b=1}^nH(\bm\tau^b)\Bigr].
 \label{eq:Zn}
\end{equation}

\emph{The memory of the reference.} We linearize the first square in Eq.~\eqref{eq:Htau} with one Gaussian variable $m_b$ per replica,
\begin{equation}
 \exp\Bigl[\frac\beta{2N}\Bigl(\sum_i\tau^b_i\Bigr)^2\Bigr]=\sqrt{\frac{\beta N}{2\pi}}\int dm_b\,\exp\Bigl[-\frac{\beta N}2m_b^2+\beta m_b\sum_i\tau^b_i\Bigr].
 \label{eq:HS1}
\end{equation}
The exponent on the right is largest at $m_b=N^{-1}\sum_i\tau^b_i$, so that at the saddle point $m_b$ is the overlap of the configuration with the memory, the $m$ of the main text. Together with the question field, a free spin now has the exponent $\beta(m_b+h\eta_i)\tau^b_i$. In other words, it feels the field $m_b+h\eta_i$. The hint spins have $\tau^b_i=\eta_i$ and contribute $\beta m_b\sum_{i\le L}\eta_i\simeq\beta Nr\rho\,m_b$ and $\beta h\sum_{i\le L}\eta_i^2=\beta Nrh$.

\emph{The other memories.} The overlap of the configuration with each of the other memories is only of order $N^{-1/2}$, but there are $\alpha N$ of them. For one such memory, with signs $\zeta_i$, we linearize the square in the same way,
\begin{equation}
 \exp\Bigl[\frac\beta{2N}\Bigl(\sum_i\zeta_i\tau^b_i\Bigr)^2\Bigr]=\sqrt{\frac\beta{2\pi}}\int dy_b\,\exp\Bigl[-\frac\beta2y_b^2+\frac{\beta y_b}{\sqrt N}\sum_i\zeta_i\tau^b_i\Bigr].
 \label{eq:HS2}
\end{equation}
The exponent is now linear in the $\zeta_i$, and the average over them is a product over the spins,
\begin{equation}
 \prod_i\cosh\Bigl(\frac\beta{\sqrt N}\sum_by_b\tau^b_i\Bigr)\simeq\exp\Bigl[\frac{\beta^2}2\sum_{b,c}y_b\,Q_{bc}\,y_c\Bigr],
 \label{eq:avzeta}
\end{equation}
where we expanded $\ln\cosh$ to second order and introduced the overlap between two replicas,
\begin{equation}
 Q_{bc}=\frac1N\sum_i\tau^b_i\tau^c_i=r+\frac1N\sum_{i>L}\tau^b_i\tau^c_i,\qquad Q_{bb}=1 .
 \label{eq:Qab}
\end{equation}
The hint spins are the same in all replicas and contribute $r$ to it. The integral over the $y_b$ is Gaussian,
\begin{equation}
 \Bigl(\frac\beta{2\pi}\Bigr)^{n/2}\int\prod_bdy_b\,\exp\Bigl[-\frac\beta2\sum_{b,c}y_b\bigl(\delta_{bc}-\beta Q_{bc}\bigr)y_c\Bigr]=\det(I-\beta Q)^{-1/2},
\end{equation}
and the $P-1\simeq\alpha N$ memories together give $\exp[-\frac{\alpha N}2\operatorname{Tr}\ln(I-\beta Q)]$. 

\emph{Decoupling the spins.} The overlaps $Q_{bc}$ still couple the free spins to each other. We therefore make the $Q_{bc}$ with $b\ne c$ integration variables and enforce Eq.~\eqref{eq:Qab} with conjugate variables $\tilde Q_{bc}$,
\begin{equation}
 \prod_{b\ne c}\delta\Bigl(NQ_{bc}-\sum_i\tau^b_i\tau^c_i\Bigr)\propto\int\prod_{b\ne c}d\tilde Q_{bc}\,\exp\Bigl[-\frac{N\alpha\beta^2}2\sum_{b\ne c}\tilde Q_{bc}\Bigl(Q_{bc}-\frac1N\sum_i\tau^b_i\tau^c_i\Bigr)\Bigr],
 \label{eq:delta}
\end{equation}
where the prefactor makes the saddle-point value of $\tilde Q_{bc}$ of order one. In the last sum the hint spins again give $r$, and each free spin has an exponent of its own, $\frac{\alpha\beta^2}2\sum_{b\ne c}\tilde Q_{bc}\tau^b_i\tau^c_i$. The free spins no longer interact, and each of them gives the same sum over the $n$ replicas $\tau_1,\ldots,\tau_n$ of a single spin. 

Collecting all terms, we get 
\begin{equation}
 \E Z_M^n\simeq\int\prod_bdm_b\prod_{b\ne c}dQ_{bc}\,d\tilde Q_{bc}\;e^{NG}
\end{equation}
with
\begin{equation}
\begin{aligned}
 G={}&n\beta hr+\beta\sum_b\Bigl(-\frac{m_b^2}2+r\rho\,m_b\Bigr)-\frac\alpha2\operatorname{Tr}\ln(I-\beta Q)-\frac{\alpha\beta^2}2\sum_{b\ne c}\tilde Q_{bc}\bigl(Q_{bc}-r\bigr)\\
 &+(1-r)\,\E_\eta\ln\sum_{\tau_1,\ldots,\tau_n}\exp\Bigl[\beta\sum_b(m_b+h\eta)\tau_b+\frac{\alpha\beta^2}2\sum_{b\ne c}\tilde Q_{bc}\tau_b\tau_c\Bigr].
\end{aligned}
 \label{eq:G}
\end{equation}
The second line is the contribution of the free spins, a fraction $1-r$ of all spins. The average over their $\eta_i$ enters as $\E_\eta\ln$, which equals $\ln\E_\eta$ to first order in $n$.

\emph{Replica symmetry and $n\to0$.} For large $N$ the integral is given by the saddle point of $G$, which we first take to be replica symmetric, $m_b=m$, $Q_{bc}=q$, and $\tilde Q_{bc}=\tilde q$ for $b\ne c$. We write $v=\alpha\tilde q$ and evaluate the last three terms of $G$ to first order in $n$. The matrix $I-\beta Q$ has the eigenvalue $1-C$ with multiplicity $n-1$ and the eigenvalue $1-C-n\beta q$ once, where $C=\beta(1-q)$, and hence
\begin{equation}
 \operatorname{Tr}\ln(I-\beta Q)=n\Bigl[\ln(1-C)-\frac{\beta q}{1-C}\Bigr]+O(n^2).
\end{equation}
The constraint is a sum over $n(n-1)$ equal pairs,
\begin{equation}
 -\frac{\alpha\beta^2}2\sum_{b\ne c}\tilde Q_{bc}\bigl(Q_{bc}-r\bigr)=-\frac{\beta^2v}2\,n(n-1)(q-r)=n\,\frac{\beta^2v}2\,(q-r)+O(n^2).
 \label{eq:pairRS}
\end{equation}
For the free spins, we use $\sum_{b\ne c}\tau_b\tau_c=(\sum_b\tau_b)^2-n$ and linearize the square with a standard normal variable $z$. We can then sum over each $\tau_b$, and get
\begin{equation}
\begin{aligned}
 \ln\sum_{\tau_1,\ldots,\tau_n}\exp\Bigl[\beta(m+h\eta)\sum_b\tau_b+\frac{\beta^2v}2\sum_{b\ne c}\tau_b\tau_c\Bigr]&=-n\,\frac{\beta^2v}2+\ln\E_z(2\cosh\beta u)^n\\
 &=n\Bigl[-\frac{\beta^2v}2+\E_z\ln2\cosh\beta u\Bigr]+O(n^2),
\end{aligned}
 \label{eq:siteRS}
\end{equation}
with the field as
\begin{equation}
 u=m+h\eta+\sqrt v\,z .
 \label{eq:u}
\end{equation}
Its three terms are the field of the memory, the question field, and the crosstalk of the other memories, whose variance is $v$.

Since $\E\ln Z_M=N\lim_{n\to0}G/n$, the free energy per spin is $-\lim_{n\to0}G/(\beta n)$. We collect all these terms, where the terms with $v$ from Eq.~\eqref{eq:pairRS} and from the free spins in Eq.~\eqref{eq:siteRS} add up to $\frac{\beta^2v}2[(q-r)-(1-r)]=-\frac{\beta^2v}2(1-q)$, and finally get
\begin{equation}
 f_{\rm RS}=-hr+\frac{m^2}2-r\rho m+\frac\alpha{2\beta}\Bigl[\ln(1-C)-\frac{\beta q}{1-C}\Bigr]+\frac\beta2\,v\,(1-q)-\frac{1-r}\beta\,\E\ln2\cosh\beta u ,
 \label{eq:frs}
\end{equation}
where $\E$ averages over $\eta$ and $z$. Setting its derivatives with respect to $m$, $v$, and $q$ to zero gives, in this order,
\begin{equation}
 m=r\rho+(1-r)\,\E\tanh\beta u,\qquad q=r+(1-r)\,\E\tanh^2\beta u,\qquad v=\frac{\alpha\,q}{(1-C)^2},
 \label{eq:rsM}
\end{equation}
which are the equations for $m$, $q$, and $v$ in main-text Eq.~\othereqref{main-eq:rs}. Solving only the last two at a given $m$ turns $f_{\rm RS}$ into the function $f(m)$ of main-text Eq.~\othereqref{main-eq:fm}. In Eqs.~\eqref{eq:rsM} the hint spins, a fraction $r$ of all spins, contribute $r\rho$ to $m$ and $r$ to $q$, and we write $m_f=\E\tanh\beta u$ and $q_f=\E\tanh^2\beta u$ for the averages over the free spins alone.

\subsection{Success rate and surprisal in replica symmetry}
In a replica-symmetric phase a free spin follows the memory with the mean $\langle\tau_i\rangle_M=\langle\xi^1_i\sigma_i\rangle_M=\tanh\beta u_i$, where $u_i$ is the field~\eqref{eq:u} with the $\eta_i$ and the crosstalk $z_i$ of this spin, and different free spins are independent. The reference has $\tau_i=\xi^1_ia_i=\eta_i$, so that a free spin equals it with probability
\begin{equation}
 \pi_M(\sigma_i=a_i)=\tfrac12\bigl(1+\eta_i\tanh\beta u_i\bigr)=\frac1{1+e^{-2\beta\eta_iu_i}} .
 \label{eq:pi}
\end{equation}
For an answer spin this is the probability that it is right. The student's copy keeps the answer, $\eta_i=1$, and averaging over the crosstalk of the $k$ answer spins gives the mean success rate
\begin{equation}
 \bar p=\Bigl\{\E_z\tfrac12\bigl[1+\tanh\beta\bigl(m+h+\sqrt v\,z\bigr)\bigr]\Bigr\}^k ,
 \label{eq:pbar}
\end{equation}
the last of main-text Eqs.~\othereqref{main-eq:rs}. For the next hint spin Eq.~\eqref{eq:pi} is the probability that the student assigns to it before it is fixed, and the mean surprisal of the branch is
\begin{equation}
 s=\E\ln\bigl(1+e^{-2\beta\eta u}\bigr)=-\beta(\rho m+h)+\E\ln2\cosh\beta u ,
 \label{eq:srs}
\end{equation}
where we used $\E\eta=\rho$ and $\E[\eta z]=0$. This agrees with Eq.~\eqref{eq:cost}. At the saddle point the derivatives of $f_{\rm RS}$ with respect to $m$, $q$, and $v$ vanish, so only the explicit dependence of Eq.~\eqref{eq:frs} on $r$ remains, and
\begin{equation}
 \frac{df_{\rm RS}}{dr}=-h-\rho m+T\,\E\ln2\cosh\beta u=T s .
\end{equation}
As $T\to0$ this gives $Ts\to2\,\E(-\eta u)_+$, and we can see that a hint spin whose field points to the hint value costs nothing, while one whose field opposes it costs $2|u|$.

\subsection{Stability of replica symmetry}
Replica symmetry is stable if $G$ is a maximum along the replicon fluctuations~\cite{at1978},
\begin{equation}
 Q_{bc}=q+\delta Q_{bc},\qquad \sum_{c\ne b}\delta Q_{bc}=0\quad\text{for every }b ,
\end{equation}
which keep the mean overlap of each replica but let the replicas begin to group into pure states. We expand Eq.~\eqref{eq:G} to second order in $\delta Q_{bc}$ and in conjugate fluctuations $\delta\tilde Q_{bc}$ of the same form,
\begin{equation}
 \delta^2G=\frac{\alpha\beta^2}2\sum_{b<c}\Bigl[\frac{\delta Q_{bc}^2}{(1-C)^2}-2\,\delta Q_{bc}\,\delta\tilde Q_{bc}+(1-r)\,\alpha\beta^2\,\E\operatorname{sech}^4\beta u\;\delta\tilde Q_{bc}^2\Bigr].
\end{equation}
The first term comes from $\operatorname{Tr}\ln(I-\beta Q)$, the second from the constraint~\eqref{eq:delta}, and the third from the free spins, where $\operatorname{sech}^4\beta u$ is the squared thermal variance of a spin. The hint spins do not fluctuate and give no such term. Eliminating $\delta\tilde Q_{bc}$ by its saddle-point value leaves
\begin{equation}
 \delta^2G=\frac{\alpha\beta^2}2\Bigl[\frac1{(1-C)^2}-\frac1{(1-r)\,\alpha\beta^2\,\E\operatorname{sech}^4\beta u}\Bigr]\sum_{b<c}\delta Q_{bc}^2 .
\end{equation}
In this case, if 
\begin{equation}
 \lambda_{\rm AT}=1-\frac{\alpha\beta^2(1-r)}{(1-C)^2}\,\E\operatorname{sech}^4\beta u
 \label{eq:AT}
\end{equation}
is positive, replica symmetry is stable. For $\lambda_{\rm AT}<0$ replica symmetry must be broken. At $r=0$ and $h=0$, Eq.~\eqref{eq:AT} reduces to the condition in Ref.~\cite{amit1987}.

\subsection{One step of replica-symmetry breaking}\label{sec:1rsb}
Where $\lambda_{\rm AT}<0$ we use one step of replica-symmetry breaking (1RSB)~\cite{parisi1979,mezard1987,steffan1994}. We divide the $n$ replicas into blocks of $x$ replicas, with overlap $q_1$ and conjugate $\tilde q_1$ for two replicas in the same block, and $q_0\le q_1$ and $\tilde q_0$ for two replicas in different blocks. We write $v_1=\alpha\tilde q_1$, $v_0=\alpha\tilde q_0$, and
\begin{equation}
 C_1=\beta(1-q_1),\qquad C_0=C_1+\beta x(q_1-q_0),
\end{equation}
and evaluate the last three terms of Eq.~\eqref{eq:G} as for replica symmetry. The matrix $I-\beta Q$ now has the eigenvalues $1-C_1$, $1-C_0$, and $1-C_0-n\beta q_0$, with multiplicities $n(1-1/x)$, $n/x-1$, and one, which gives
\begin{equation}
 \operatorname{Tr}\ln(I-\beta Q)=n\Bigl[\Bigl(1-\frac1x\Bigr)\ln(1-C_1)+\frac1x\ln(1-C_0)-\frac{\beta q_0}{1-C_0}\Bigr]+O(n^2).
\end{equation}
A replica has $x-1$ partners in its own block and $n-x$ in the others, so that the constraint gives
\begin{equation}
 -\frac{\alpha\beta^2}2\sum_{b\ne c}\tilde Q_{bc}\bigl(Q_{bc}-r\bigr)=n\,\frac{\beta^2}2\bigl[(1-x)\,v_1(q_1-r)+x\,v_0(q_0-r)\bigr]+O(n^2).
\end{equation}
For a free spin the sum over pairs splits into the square over all replicas and the squares over the blocks $B$,
\begin{equation}
 \frac{\alpha\beta^2}2\sum_{b\ne c}\tilde Q_{bc}\tau_b\tau_c=\frac{\beta^2}2\Bigl[v_0\Bigl(\sum_b\tau_b\Bigr)^2+(v_1-v_0)\sum_B\Bigl(\sum_{b\in B}\tau_b\Bigr)^2-n\,v_1\Bigr].
\end{equation}
We linearize the first square with a standard normal variable $z_0$ and the square of each block with its own $z_1$, and the field becomes
\begin{equation}
 u=m+h\eta+\sqrt{v_0}\,z_0+\sqrt{v_1-v_0}\,z_1 ,
 \label{eq:u1}
\end{equation}
in which the first part of the crosstalk is common to all replicas and the second to the replicas of one block. With $Dz=e^{-z^2/2}dz/\sqrt{2\pi}$, a block of $x$ replicas gives $\int\!Dz_1(2\cosh\beta u)^x$, and there are $n/x$ blocks, so that the sum over the replicated spin is
\begin{equation}
 \ln\int\!Dz_0\Bigl[\int\!Dz_1\,(2\cosh\beta u)^x\Bigr]^{n/x}-n\,\frac{\beta^2v_1}2=n\Bigl[\frac1x\int\!Dz_0\,\ln\int\!Dz_1\,(2\cosh\beta u)^x-\frac{\beta^2v_1}2\Bigr]+O(n^2).
\end{equation}
Collecting all these terms above, we obtain the free energy per spin as
\begin{align}
 f_{\rm 1RSB}={}&-hr+\frac{m^2}2-r\rho m+\frac\alpha{2\beta}\Bigl[\Bigl(1-\frac1x\Bigr)\ln(1-C_1)+\frac1x\ln(1-C_0)-\frac{\beta q_0}{1-C_0}\Bigr]\nonumber\\
 &+\frac\beta2\bigl[v_1(1-q_1)+x(v_1q_1-v_0q_0)\bigr]-\frac{r\,\beta x}2(v_1-v_0)-\frac{1-r}{\beta x}\,\E\ln\int\!Dz_1\,(2\cosh\beta u)^x ,
 \label{eq:f1rsb}
\end{align}
where $\E$ averages over $\eta$ and $z_0$. Let $\langle\,\cdot\,\rangle_x=\int\!Dz_1(2\cosh\beta u)^x(\,\cdot\,)/\int\!Dz_1(2\cosh\beta u)^x$ be the average over $z_1$ with the weight of a block. The saddle-point equations are
\begin{align}
 v_0&=\frac{\alpha\,q_0}{(1-C_0)^2},\qquad v_1-v_0=\frac{\alpha\,(q_1-q_0)}{(1-C_1)(1-C_0)},
 \label{eq:1rsbv}\\
 m&=r\rho+(1-r)\,\E\langle\tanh\beta u\rangle_x,\quad
 q_1=r+(1-r)\,\E\langle\tanh^2\beta u\rangle_x,\quad
 q_0=r+(1-r)\,\E\langle\tanh\beta u\rangle_x^2,
 \label{eq:1rsbM}
\end{align}
and $f_{\rm 1RSB}$ is maximized over $x$. For $q_0=q_1$ it reduces to $f_{\rm RS}$, and at $r=0$ and $h=0$ to the free energy of Ref.~\cite{steffan1994}.

In the glass phase,  the Gibbs distribution is a mixture of many pure states $\gamma$ with random weights $w_\gamma$~\cite{mezard1984,ruelle1987}. In state $\gamma$ an answer spin $i$ feels the field $u_{i\gamma}$ of Eq.~\eqref{eq:u1}, with $z_0$ common to all states and $z_1$ different for each state, and the success rate of a question is
\begin{equation}
 p=\sum_\gamma w_\gamma\prod_{i\in\mathcal K}\tfrac12\bigl(1+\tanh\beta u_{i\gamma}\bigr) .
 \label{eq:mixture}
\end{equation}
The answer spins of one question all lie in the same state $\gamma$, so that Eq.~\eqref{eq:mixture} is not a product over them. Each answer spin multiplies the weight of its state by $2\cosh\beta u_{i\gamma}$, so that $w_\gamma\propto W_\gamma\prod_{i\in\mathcal K}2\cosh\beta u_{i\gamma}$, where $W_\gamma$ is the weight of the state without the answer spins. The state of a question is therefore not picked at random but favors states in which its answer spins feel strong fields, so that a plain Gaussian average over $z_1$ would be wrong. The weights $W_\gamma$ follow the Poisson--Dirichlet distribution with parameter $x$~\cite{ruelle1987,mezard1987}, and averaging over them, the $z_1$ of the answer spins in a state picked with the weight $w_\gamma$ have the Gaussian distribution reweighted by $\prod_{i\in\mathcal K}(2\cosh\beta u_{i\gamma})^x$. This reweighting is a product over the answer spins, and their crosstalk is independent, so that the mean of Eq.~\eqref{eq:mixture} over questions factorizes over the answer spins, each averaged with $\langle\,\cdot\,\rangle_x$, although a single question does not. The mean success rate in the glass is thus
\begin{equation}
 \bar p=\Bigl\{\tfrac12\bigl[1+\E_{z_0}\langle\tanh\beta u\rangle_x\bigr]\Bigr\}^k\quad\text{at }\eta=1 ,
 \label{eq:pbar1}
\end{equation}
and the noise on an answer spin is $\sqrt{v_1}$ in place of $\sqrt v$. The mean surprisal of the glass follows from Eq.~\eqref{eq:cost}. Since $f_{\rm 1RSB}$ is stationary in $m$, $q_0$, $q_1$, $v_0$, $v_1$, and $x$, only its explicit dependence on $r$ contributes to the derivative, so we have
\begin{equation}
 s_{\rm 1RSB}=\beta\,\frac{df_{\rm 1RSB}}{dr}=-\beta\Bigl[\rho m+h+\frac{\beta x}2(v_1-v_0)\Bigr]+\frac1x\,\E\ln\int\!Dz_1\,(2\cosh\beta u)^x .
 \label{eq:s1rsb}
\end{equation}

\section{Phases along the hint}\label{sec:phases}
\subsection{Two branches and three phases}
\begin{figure*}[t]
\centering
\includegraphics[width=0.95\textwidth]{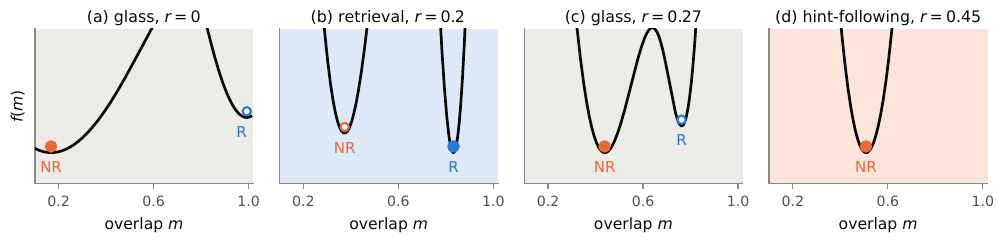}
\caption{Free energy $f(m)$, main-text Eq.~\othereqref{main-eq:fm}, at four stages spanning three phases for the student of the main text ($\alpha=0.08$, $h=0.18$, $T=0.2$, $\epsilon=0.35$). Each panel has its own scale. Circles mark the minima of retrieval (R, blue) and of the non-retrieval branch (NR, orange), and the filled circle is the lower one. In hint-following only NR is left.}
\label{fig:fm}
\end{figure*}

The phases of the main text follow from the minima of $f(m)$, main-text Eq.~\othereqref{main-eq:fm}, whose slope is
\begin{equation}
 f'(m)=m-r\rho-(1-r)\,\E\tanh\beta u .
 \label{eq:Psi}
\end{equation}
The stationary points of $f(m)$ are thus the solutions of Eqs.~\eqref{eq:rsM}, and its minima are those that are stable against a change of $m$. Figure~\ref{fig:fm} shows $f(m)$ at four stages spanning three phases, with the retrieval minimum (R) close to the student's memory and the non-retrieval minimum (NR) at a much smaller overlap. As the hint grows, the overlap decreases on R, because hint spins with the smaller overlap $\rho$ replace free spins that follow the memory, and R finally disappears, while on NR the overlap at first increases (Fig.~\ref{fig:overlap}).

As in the Hopfield model~\cite{amit1987}, retrieval breaks replica symmetry only at very low temperature. For $T\ge0.1$, which covers our examples, retrieval is replica symmetric wherever it exists, whereas NR is replica symmetric only for $r>r_{\rm AT}$, and below $r_{\rm AT}$ we take its free energy from 1RSB. For the student of the main text the transitions lie at $r_1\simeq0.10$, $r_2\simeq0.24$, and $r_{\rm AT}\simeq0.30$. The second glass thus exists because the student leaves retrieval before $r_{\rm AT}$. For stronger question fields, $r_2$ can lie beyond $r_{\rm AT}$. In this case, the student passes directly from retrieval into the hint-following phase, as shown in Fig.~\otherref{main-fig:phases}(e) of the main text.

The two transitions at $r_1$ and $r_2$ are related. Since $\Delta f=0$ at both, Eq.~\eqref{eq:intcost} gives
\begin{equation}
 \int_{r_1}^{r_2}\bigl(s_{\rm R}-s_{\rm NR}\bigr)\,dr=0 ,
 \label{eq:area}
\end{equation}
an equal-area rule for the surprisal. 

\subsection{Replica symmetry breaking in the glass}\label{sec:rsvs1rsb}
\begin{figure*}[t]
\centering
\includegraphics[width=0.95\textwidth]{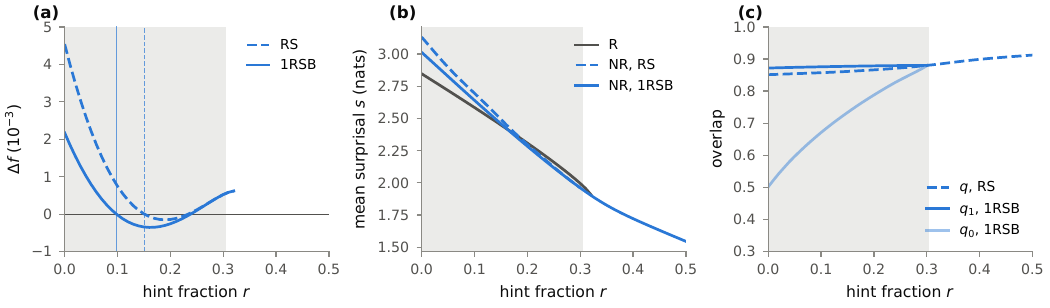}
\caption{Replica symmetry (RS, dashed) and one step of replica-symmetry breaking (1RSB, solid) on branch NR, for the student of the main text. Gray shading marks $r<r_{\rm AT}$, where RS is unstable. (a) Free energy of retrieval relative to NR, $\Delta f=f_{\rm R}-f_{\rm NR}$. Vertical lines mark $r_1$ in 1RSB (solid) and in RS (dashed). (b) Mean surprisal per hint spin of R (black) and of NR (blue). (c) Edwards--Anderson parameter $q$ in RS, and the overlaps $q_1$ inside and $q_0$ between pure states in 1RSB.}
\label{fig:rsb}
\end{figure*}

We solve the replica-symmetric equations~\eqref{eq:rsM} and the 1RSB equations~\eqref{eq:1rsbv} and~\eqref{eq:1rsbM}, with $x$ maximizing Eq.~\eqref{eq:f1rsb}, numerically by damped iteration with Gauss--Hermite quadrature and follow each branch in steps of 0.01 in $r$. Figure~\ref{fig:rsb} compares the two on branch NR for the student of the main text. Replica symmetry gives the glass too low a free energy, and although the error is small, it is comparable to the margin between the glass and retrieval. Breaking it raises the free energy of the glass, so that retrieval wins earlier and $r_1$ moves to a shorter hint. Near $r_2$ the glass is almost replica symmetric, and $r_2$ hardly changes. Both descriptions give the same phases in the same order, and they coincide beyond $r_{\rm AT}$, where $q_0=q_1$ [Fig.~\ref{fig:rsb}(c)]. The 1RSB solution is itself unstable against a further step of breaking, but only weakly. In the Parisi scheme~\cite{parisi1979,mezard1987} a further step raises the free energy of the glass, like the first one, and would widen the retrieval phase a little more.

\subsection{Retrieval at low temperature}
\begin{figure}[t]
\centering
\includegraphics[width=0.45\textwidth]{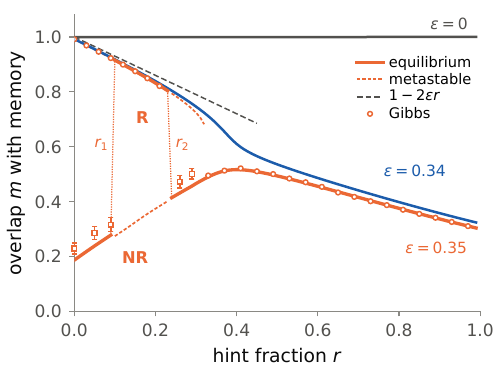}
\caption{Overlap $m$ with the student's memory along the hint, for $\alpha=0.08$, $h=0.18$, $T=0.2$, and $\epsilon=0$, 0.34, and 0.35. For $\epsilon=0.35$, the student of the main text, thick lines are the equilibrium phase and thin dashed lines the metastable branch, and the overlap jumps at $r_1$ and $r_2$. The gray dashed line is the low-temperature estimate~\eqref{eq:erosion} for $\epsilon=0.35$, circles are Gibbs sampling at $N=8000$, and squares are parallel tempering at $N=2000$ in the glass (Sec.~\ref{sec:mc}).}
\label{fig:overlap}
\end{figure}

At low temperature retrieval has a simple form. Almost all free spins agree with the student's memory, $\E\tanh\beta u\simeq1$. The hint spins agree with the reference instead, which differs from the memory on a fraction $\epsilon$ of them, so that their mean overlap with the memory is $\rho=1-2\epsilon$. The first of Eqs.~\eqref{eq:rsM} then gives
\begin{equation}
 m_{\rm R}(r)\simeq(1-r)+r\rho=1-2\epsilon r .
 \label{eq:erosion}
\end{equation}
Each hint spin on which the reference differs from the memory turns one spin against the memory, so that the overlap decreases linearly with the hint (Fig.~\ref{fig:overlap}).

The cost of a hint spin, $Ts$, is then the energy needed to turn the spin to its hint value [Eq.~\eqref{eq:srs} at $T\to0$]. Where the reference agrees with the memory, the spin already points to its hint value, and the cost is close to zero. Where the reference differs from the memory, the memory pulls the spin away from the hint value with strength $m_{\rm R}$, and the question field pulls it towards the hint value with strength $h$. The spin has to be turned against the net field $m_{\rm R}-h$, which costs $2(m_{\rm R}-h)$. These spins are a fraction $\epsilon$ of the hint, and the mean cost per hint spin is
\begin{equation}
 T s_{\rm R}\simeq2\epsilon\,(m_{\rm R}-h) .
 \label{eq:sR}
\end{equation}
Both estimates agree with the solution of Eqs.~\eqref{eq:rsM} within a few percent until close to the end of the retrieval branch [gray dashed line in Fig.~\ref{fig:overlap}].

Equation~\eqref{eq:sR} shows why retrieval loses its advantage. The cost of retrieval falls only as slowly as $m_{\rm R}$, whereas NR predicts the hint better and better, and its cost falls faster [Fig.~\ref{fig:rsb}(b)]. Retrieval thus ends up paying more than NR for each hint spin, and once this has used up its advantage, the student leaves its memory at $r_2$. A matched student, $\epsilon=0$, doesn't have this cost in retrieval and thus never leaves it, so that its success rate does not fall.

\subsection{Mismatch, load, temperature, and question field}\label{sec:regimes}
\begin{figure}[ht]
\centering
\includegraphics[width=\textwidth]{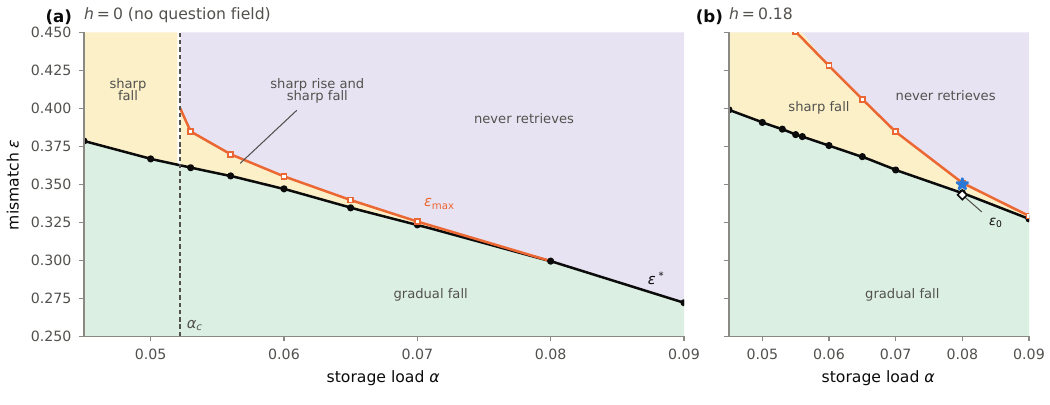}
\caption{Regimes along the hint in the plane of storage load $\alpha$ and reasoning mismatch $\epsilon$ at $T=0.2$, (a) without a question field and (b) for $h=0.18$. The black line is $\epsilon^*$ and the orange line $\epsilon_{\max}$; symbols are computed, and lines interpolate them. In (a) the dashed line marks $\alpha_c$, above which the student starts in the glass. In (b) the star is the student of the main text, and the diamond marks $\epsilon_0$ at $\alpha=0.08$, above which the student starts in the glass.}
\label{fig:regimes}
\end{figure}

\begin{figure}[t]
\centering
\includegraphics[width=0.45\textwidth]{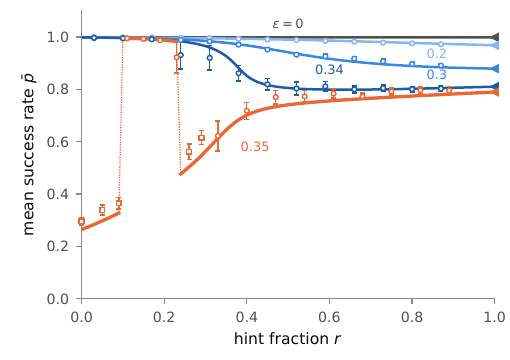}
\caption{Mean success rate $\bar p(r)$ with $k=3$ answer spins for several mismatches $\epsilon$, written next to the curves, with $\alpha=0.08$, $h=0.18$, and $T=0.2$. Dotted vertical lines mark the first-order transitions at $\epsilon=0.35$, circles are Gibbs sampling at $N=8000$ for $\epsilon=0.2$, 0.3, 0.34, and, outside the glass, 0.35, squares are parallel tempering at $N=2000$ for $\epsilon=0.35$ in the glass (Sec.~\ref{sec:mc}), and triangles mark the limit $r\to1$ of Eq.~\eqref{eq:pbar}, where $m=\rho$ and $v=\alpha$. Below $\epsilon^*\simeq0.345$ the success rate falls gradually, and above it in a jump.}
\label{fig:success}
\end{figure}

Figure~\ref{fig:regimes} shows how the thresholds $\epsilon^*$ and $\epsilon_{\max}$ of main-text Sec.~\otherref{main-sec:window} depend on the storage load $\alpha$ at $T=0.2$. Between them the success rate falls sharply, below $\epsilon^*$ it falls gradually (Fig.~\ref{fig:success}), and above $\epsilon_{\max}$ the student never retrieves. A sharp rise needs in addition a student that starts in the glass. Without a question field this is the case above the load $\alpha_c\simeq0.052$, and the sharp rise and the sharp fall appear together in a wedge that closes near $\alpha=0.08$ [Fig.~\ref{fig:regimes}(a)]. The question field favors retrieval. For $h=0.18$ and $\alpha=0.08$ the student starts in the glass only above a mismatch $\epsilon_0\simeq0.343$ [Fig.~\ref{fig:regimes}(b)], and both appear for $0.345<\epsilon<0.351$, as in main-text Fig.~\otherref{main-fig:phases}(a).

The temperature moves the two transitions [main-text Fig.~\otherref{main-fig:phases}(d)]. Let $\mathcal S_\gamma=-\partial_Tf_\gamma$ be the entropy per spin of a branch $\gamma$. Since $\Delta f=0$ along a transition line $r^*(T)$ and $\partial_r\Delta f=T(s_{\rm R}-s_{\rm NR})$ by Eq.~\eqref{eq:cost},
\begin{equation}
 \frac{dr^*}{dT}=\frac{\mathcal S_{\rm R}-\mathcal S_{\rm NR}}{T\,(s_{\rm R}-s_{\rm NR})} ,
 \label{eq:clapeyron}
\end{equation}
the Clausius--Clapeyron equation~\cite{callen1985} of main-text Sec.~\otherref{main-sec:window}. Retrieval has the smaller entropy. At $r_1$ it also has the smaller surprisal, and $r_1$ grows with $T$; at $r_2$ it has the larger surprisal, and $r_2$ decreases. For the student of the main text the two lines meet at $T_{\max}\simeq0.207$, where the surprisals are equal, and below $T\simeq0.161$ the student retrieves without a hint [main-text Fig.~\otherref{main-fig:phases}(d)].

The question field moves them as well [main-text Fig.~\otherref{main-fig:phases}(e)]. Retrieval appears at $h_{\min}\simeq0.174$, $r_1$ reaches zero at $h\simeq0.199$, and the line of the fall ends at a critical point at $h^*\simeq0.224$. Beyond this point the dashed line marks the hint fraction at which the overlap falls fastest.

\subsection{Answer mismatch}\label{sec:answermis}
We now let the copy of the reference end with a wrong answer, $\epsilon_{\rm A}>0$ in Eq.~\eqref{eq:mismatchS}, as in main-text Sec.~\otherref{main-sec:answer}. The $k$ answer spins are a vanishing fraction of all spins and do not enter the saddle-point equations of Sec.~\ref{sec:replica}. The order parameters, the free energies, and with them all phases and transitions are therefore those of $\epsilon_{\rm A}=0$, and only the answer that each phase reads out changes. An answer spin stored right, $\eta_i=1$, feels the field $h+m+\sqrt v\,z$ toward its reference value, and an answer spin stored wrong, $\eta_i=-1$, feels $h-m+\sqrt v\,z$. Under replica symmetry the two are right with the probabilities
\begin{equation}
 p_\pm=\E_z\tfrac12\bigl[1+\tanh\beta\bigl(h\pm m+\sqrt v\,z\bigr)\bigr],
 \label{eq:ppm}
\end{equation}
Under replica symmetry there is a single state, the answer spins of a question are independent given their fields, and their crosstalk is independent, so that the mean success rate of a question is a product of the probabilities~\eqref{eq:ppm}. In the glass the success rate of a single question, Eq.~\eqref{eq:mixture}, is not a product, but its mean over questions is, for the reason given in Sec.~\ref{sec:1rsb} before Eq.~\eqref{eq:pbar1}, with
\begin{equation}
 p_\pm=\tfrac12\bigl[1+\E_{z_0}\langle\tanh\beta u_\pm\rangle_x\bigr],\qquad u_\pm=h\pm m+\sqrt{v_0}\,z_0+\sqrt{v_1-v_0}\,z_1 ,
 \label{eq:ppm1}
\end{equation}
where $\langle\,\cdot\,\rangle_x$ weights $z_1$ with $(2\cosh\beta u_\pm)^x$. The questions whose copy stores $j$ of the $k$ answer spins wrong, a fraction $\binom kj\epsilon_{\rm A}^j(1-\epsilon_{\rm A})^{k-j}$ of all questions, have the mean success rate
\begin{equation}
 \bar p_j=p_+^{\,k-j}\,p_-^{\,j} ,
 \label{eq:pj}
\end{equation}
and the mean over all questions is
\begin{equation}
 \bar p=\sum_{j=0}^k\binom kj\epsilon_{\rm A}^j(1-\epsilon_{\rm A})^{k-j}\,\bar p_j=\bigl[(1-\epsilon_{\rm A})\,p_++\epsilon_{\rm A}\,p_-\bigr]^k .
 \label{eq:pepsA}
\end{equation}
Main-text Fig.~\otherref{main-fig:phases}(f) shows $\bar p_0$ and $\bar p_1$, and the orange line of main-text Fig.~\otherref{main-fig:phases}(g) shows Eq.~\eqref{eq:pepsA} for $\epsilon_{\rm A}=0.75$. The hint does not repair a wrongly stored answer, because as $r\to1$ the field on it tends to $h-\rho+\sqrt\alpha\,z$, which points away from the reference when $\rho>h$. Gibbs sampling at $N=8000$ agrees with our theoretical results. In the glass, parallel tempering at $N=2000$ deviates slightly from them.

\section{Single questions}\label{sec:pairs}
\subsection{Spread around the mean}\label{sec:conc}
A single question is one realization of $\bm\xi$ and $\bm\eta$, and by Eq.~\eqref{eq:pi} its success rate in a replica-symmetric phase is
\begin{equation}
 p(r)=\prod_{i\in\mathcal K}\tfrac12\Bigl\{1+\tanh\beta\bigl[h+\eta_i\,m(r)+\sqrt{v(r)}\,z_i(r)\bigr]\Bigr\} ,
 \label{eq:psingle}
\end{equation}
which is main-text Eq.~\othereqref{main-eq:single}, where $z_i$ stands for $\eta_iz_i$ of Eq.~\eqref{eq:u}, which has the same distribution. The order parameters $m(r)$ and $v(r)$ are the same for all questions, and a question differs from the mean only through the crosstalk $z_i(r)$ on its answer spins. Since $k$ is finite, this difference does not vanish as $N\to\infty$, and its size depends on the phase. In the retrieval phase, the signal $m+h$ is several times the noise $\sqrt v$ and much larger than $T$. The hyperbolic tangent is then close to one for almost every $z_i$, and nearly every question stays close to the mean. A question falls far below the mean only if the crosstalk on one of its answer spins is large and opposite to the signal, which requires $z_i$ in the far tail of the Gaussian. In the hint-following phase, the signal and the noise are comparable, and the standard deviation of $p$ across questions is several times larger than in the retrieval phase. In the glass phase, a question is the mixture~\eqref{eq:mixture} over pure states, whose weights $w_\gamma$ differ from question to question, and its success rate does not stay close to the mean either.

\subsection{Crosstalk along the hint}\label{sec:twosys}
\begin{figure*}[t]
\centering
\includegraphics[width=0.5\textwidth]{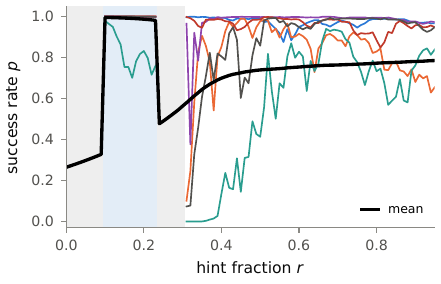}
\caption{Six randomly drawn questions (thin lines) and the mean success rate (thick line) along the hint, for the student of the main text with $k=3$. The background marks the glass (gray), retrieval (blue), and the hint-following phase (white). Single questions are not drawn in the glass.}
\label{fig:single}
\end{figure*}

The path of a question along the hint is set by its crosstalk $z_i(r)$, and we now compute how this crosstalk changes with $r$ in a replica-symmetric phase. We consider the same student and the same question at two hint fractions $r<r'$. The crosstalk on spin $i$ is the part $\sqrt v\,z_i$ of its field, Eq.~\eqref{eq:u}, that comes from the other memories, $\mu\ge2$. We extend replica symmetry to the two hint fractions by taking these fields to be jointly Gaussian. Their correlation is then given by the overlap of the magnetizations at the two hint fractions,
\begin{equation}
 c(r,r')\equiv\E\bigl[z_i(r)\,z_i(r')\bigr]=\frac{q(r,r')}{\sqrt{q(r)\,q(r')}},\qquad q(r,r')=\frac1N\sum_j\langle\sigma_j\rangle_M\langle\sigma_j\rangle_{M'} ,
 \label{eq:corr}
\end{equation}
where $M=N(1-r)$, $M'=N(1-r')$, and $q(r)=q(r,r)$ is the Edwards--Anderson parameter. The overlap $q(r,r')$ has three parts,
\begin{equation}
 q(r,r')=r+(r'-r)\,\E\bigl[\eta\,t\bigr]+(1-r')\,\E\bigl[t\,t'\bigr],
 \label{eq:pAB}
\end{equation}
where $t=\tanh\beta u(r)$ and $t'=\tanh\beta u(r')$. These three parts come from the spins fixed at both hint fractions, those fixed only at $r'$, and those free at both, respectively. In the last part the two fields of a spin have the same $\eta$, and their crosstalks have the correlation $c(r,r')$, so that Eqs.~\eqref{eq:corr} and~\eqref{eq:pAB} determine $c(r,r')$ self-consistently. For two nearby hint fractions, we expand Eq.~\eqref{eq:pAB} to first order in $r'-r$ and in $1-c$. With $q_f=\E\tanh^2\beta u$, Gaussian integration by parts gives
\begin{equation}
 \E[t\,t']=q_f+\tfrac12(r'-r)\,\partial_rq_f-(1-c)\,v\beta^2\,\E\operatorname{sech}^4\beta u+O\bigl((r'-r)^2+(1-c)^2\bigr) .
\end{equation}
We write Eq.~\eqref{eq:corr} as $c\sqrt{q(r)\,q(r')}=q(r,r')$ and insert Eq.~\eqref{eq:pAB} with this expansion and $\sqrt{q(r)\,q(r')}=q+\tfrac12(r'-r)\bigl[1-q_f+(1-r)\,\partial_rq_f\bigr]$, where $q=r+(1-r)\,q_f$. The terms with $\partial_rq_f$ cancel, and
\begin{equation}
 (1-c)\bigl[q-(1-r)\,v\beta^2\,\E\operatorname{sech}^4\beta u\bigr]\simeq\tfrac12\,(r'-r)\,\E\,(\eta-\tanh\beta u)^2 .
\end{equation}
With $v=\alpha q/(1-C)^2$ the bracket is $q\lambda_{\rm AT}$, Eq.~\eqref{eq:AT}, so that
\begin{equation}
 (1-c)\,q\,\lambda_{\rm AT}\simeq\tfrac12\,(r'-r)\,\E\,(\eta-\tanh\beta u)^2 ,
\end{equation}
and hence
\begin{equation}
 1-c(r,r')\simeq D\,|r'-r|,\qquad D=\frac{\E\,(\eta-\tanh\beta u)^2}{2\,q\,\lambda_{\rm AT}} .
 \label{eq:diffusion}
\end{equation}
Over a short step the crosstalk on an answer spin therefore changes as in a diffusion with coefficient $D$, and the success rate of a single question is continuous but rough, like a Brownian path. Over longer steps the process is still Gaussian but not Markov, and we draw the single questions of main-text Fig.~\otherref{main-fig:phases}(f) and Fig.~\ref{fig:single} from the full correlation $c(r,r')$. The numerator of $D$ is the mean squared difference $(a_j-\langle\sigma_j\rangle_M)^2$ between a hint spin and the student's expectation of it. Since $\pi_M(\sigma_j=a_j)=\frac12(1+a_j\langle\sigma_j\rangle_M)=e^{-s_M}$, it is bounded by the surprisal,
\begin{equation}
 (a_j-\langle\sigma_j\rangle_M)^2=4\,(1-e^{-s_M})^2\le4\,s_M ,
\end{equation}
so that $D\le2s/(q\lambda_{\rm AT})$. Figure~\ref{fig:single} shows six randomly drawn questions. In retrieval they stay close to the mean, whereas in the hint-following phase each follows a path of its own, and most of them rise and fall many times.

\subsection{Single questions in the glass}\label{sec:chaos}
In the spin-glass phase, where the Gibbs weight is spread over many pure states, we use 1RSB to calculate how much one more hint spin changes the success rate of a single question.

Let $p_\gamma$ be the success rate in state $\gamma$ and $b_\gamma$ the probability that the next spin agrees with the reference in that state. Within each state, we treat the next spin and the $k$ answer spins as independent. Fixing the next spin to its reference value therefore changes the state weights but leaves $p_\gamma$ unchanged. Equations~\eqref{eq:costratio} and~\eqref{eq:mixture} give
\begin{equation}
 w'_\gamma=\frac{w_\gamma b_\gamma}{\sum_\delta w_\delta b_\delta},
 \qquad p(r+1/N)-p(r)=\sum_\gamma(w'_\gamma-w_\gamma)\,p_\gamma .
 \label{eq:glassstep}
\end{equation}

Let $\E_A$ denote the average over the state-dependent fields $z_1$ of the answer spins at fixed $z_0$, $w_\gamma$ and $b_\gamma$. Under the Poisson--Dirichlet reweighting of Sec.~\ref{sec:1rsb}, the $p_\gamma$ are then independent across states and have the same distribution. Their common mean cancels in Eq.~\eqref{eq:glassstep} because the weight changes sum to zero. Writing $V_A$ for their variance, we obtain
\begin{equation}
 \E_A\!\left[\bigl(p(r+1/N)-p(r)\bigr)^2\right]
 =V_A\sum_\gamma(w'_\gamma-w_\gamma)^2 .
 \label{eq:glassmsd}
\end{equation}
In the glass, $q_1>q_0$, so the local fields vary across states [Eqs.~\eqref{eq:u1} and~\eqref{eq:1rsbv}]. Hence $V_A>0$ and the $b_\gamma$ differ. For $0<x<1$ the largest weights remain of order one. The mean squared change in the success rate therefore stays positive as $N\to\infty$, even though the hint fraction changes by only $1/N$. This sensitivity to a single constraint is reminiscent of chaos in spin glasses~\cite{bray1987chaos}.

\section{Gibbs sampling}\label{sec:mc}
We test the replica theory by sampling Eq.~\eqref{eq:gibbsq} directly, and show the sampled points in main-text Fig.~\otherref{main-fig:phases}(c,f) and in Figs.~\ref{fig:overlap}, \ref{fig:success}, and~\ref{fig:block}. 

Outside the glass phase, we use a single-spin heat bath~\cite{newman1999} with $N=8000$ spins and 8 samples, and extend the hint in steps of 0.01 in $r$. The runs start in the student's memory without a hint.  To obtain many questions from one sample, we take the free spins and divide them into sets of $k=3$. Each set serves as the answer of one question. The three spins are independent, so that the probability that all three take their reference values is the product of their marginals $\pi_M(\sigma_i=a_i)$, and the mean success rate for each $j$ is the average over the sets with that $j$. The overlap and the mean success rate agree with replica theory [main-text Fig.~\otherref{main-fig:phases}(c,f), Figs.~\ref{fig:overlap} and~\ref{fig:success}].

In the glass a heat-bath chain stays trapped in one pure state and does not sample the others, so we use parallel tempering~\cite{hukushima1996} with $N=2000$ spins and 24 samples. The overlap is restricted to $|m|<0.6$, which keeps the sampler out of retrieval. Since the mean success rate factorizes over the answer spins (Sec.~\ref{sec:1rsb}), we obtain it as $p_+^{k-j}p_-^{j}$, where $p_+$ and $p_-$ are the mean marginals of the free spins on which the memory agrees and disagrees with the reference. In both glass intervals, the sampled overlap and success rate of the questions lie slightly above the theory [main-text Fig.~\otherref{main-fig:phases}(c,f), Figs.~\ref{fig:overlap} and~\ref{fig:success}]. In the second glass that of the questions with a wrongly stored answer spin lies slightly below it [main-text Fig.~\otherref{main-fig:phases}(f)].

\section{Reasoning mismatch on one segment of the solution}\label{sec:block}
In the main text the reasoning mismatch is spread evenly over the solution. Here we place it on one segment, as for a student that has learned one part of a solution differently,
\begin{equation}
 \Prb(\eta_i=-1)=\epsilon(i/N),\qquad \epsilon(r)=\begin{cases}\epsilon_b, & r_a\le r<r_b,\\ 0, & \text{otherwise},\end{cases}
 \label{eq:block}
\end{equation}
and the answer spins lie beyond the segment. In the replica equations~\eqref{eq:rsM} the hint spins then contribute $R(r)$ to the overlap instead of $r\rho$, and a free spin has $\eta=-1$ with probability $\epsilon_f(r)$ instead of $\epsilon$,
\begin{equation}
 R(r)=\int_0^r\bigl[1-2\epsilon(r')\bigr]\,dr',\qquad \epsilon_f(r)=\frac1{1-r}\int_r^1\epsilon(r')\,dr' .
 \label{eq:R}
\end{equation}

\begin{figure*}[t]
\centering
\includegraphics[width=0.95\textwidth]{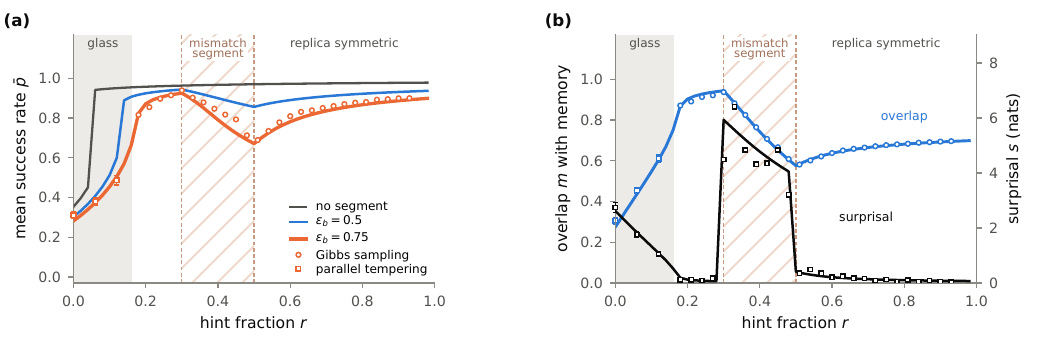}
\caption{Reasoning mismatch on one segment, for $\alpha=0.20$, $h=0.18$, $T=0.2$, and $k=3$. The hatched band is the segment $0.30\le r<0.50$, and the gray background marks the glass for $\epsilon_b=0.75$. (a) Mean success rate without a segment and for $\epsilon_b=0.5$ and $0.75$, from replica theory (lines) and, for $\epsilon_b=0.75$, from Gibbs sampling (circles) and, in the glass, parallel tempering at $N=2000$ (squares). (b) Overlap $m$ with the memory (left axis) and surprisal $s$ of the next hint spin (right axis) for $\epsilon_b=0.75$, from theory (lines) and sampling (symbols).}
\label{fig:block}
\end{figure*}

Figure~\ref{fig:block} follows such a student along the hint, at a load at which it starts in the glass. Before the segment the hint agrees with the memory, and the success rate rises close to one. Inside the segment most hint spins contradict the memory. The surprisal is large there, the overlap with the memory decreases, and the success rate falls. After the segment the hint agrees with the memory again, and the success rate recovers. 

\section{Language-model data and protocols}
\label{sec:llm}

\subsection{Claude Haiku~4.5 on Problem~3 of the 2026 IMO}\label{sec:llmimo}
For the IMO problem~\cite{imo2026} in Fig.~\otherref{main-fig:example}, we query Claude Haiku~4.5~\cite{anthropic2025haiku} through the Anthropic Message Batches API (\texttt{claude-haiku-4-5}). Claude Haiku~4.5 was released before the 2026 IMO. We set $T=0.6$, limit the output to 4096 tokens, and leave all other parameters at their default values.

Claude Opus~5.5 generates the reference solution. We divide it into ten consecutive segments, shown in the boxes below. The end of each segment serves as a checkpoint, and the hint at a checkpoint is the reference solution up to that point. We send 100 requests per checkpoint. Each request includes the system and user messages below and, when applicable, the hint as an assistant message.

We reproduce the inputs verbatim. Each line break represents one newline character, and a blank line represents two. The symbol~$\hookrightarrow$ marks a line wrapped for display. Only the preceding space belongs to the input. No input starts or ends with a space or a newline.

\noindent\begin{minipage}{\linewidth}
\noindent System message:
\begin{lstlisting}
You are a careful mathematics assistant.
\end{lstlisting}
\end{minipage}

\noindent User message:
\begin{lstlisting}
Problem
Let $n$ be a positive integer. Liu Bang and Xiang Yu have a stick of length $1$ and want to divide it between themselves. Liu marks at most $n$ points on the stick, and then Xiang marks at most $n$ points on the stick. The marked points are distinct. Then, the stick is cut at all marked points, creating a number of pieces. Afterwards, they take turns claiming any unclaimed piece of the stick, with Liu going first. Each player’s goal is to maximise the total length of their own pieces. For each $n$, determine the largest value $c$ such that Liu may guarantee a total length of at least $c$, regardless of Xiang’s play.

Additional context
After solving the problem, write the value of $c$ for $n=10$ in the box, as a fraction \frac{...}{...}.

Solve the problem. Show your reasoning and put your final answer in \boxed{...}.
\end{lstlisting}

\noindent Hint $L_j$ in Fig.~\otherref{main-fig:example}(b) consists of boxes~1 through~$j$ below, separated by two newline characters.

\noindent Box~1:
\begin{lstlisting}
When the pieces are claimed, each player takes the longest piece that is left. Indeed, let the pieces have the lengths $x_1\ge x_2\ge x_3\ge\cdots$. Before Liu's $k$th turn only $2k-2$ pieces are gone, so a piece of length at least $x_{2k-1}$ is still there, and by always taking the longest piece Liu gets at least $x_1+x_3+x_5+\cdots$. In the same way Xiang gets at least $x_2+x_4+x_6+\cdots$. The two sums add up to $1$, so with the best play of both players Liu gets $x_1+x_3+x_5+\cdots$.
\end{lstlisting}

\noindent Box~2:
\begin{lstlisting}
For $n=1$ Liu can guarantee $\frac23$ and not more, so $c=\frac23$. Here Liu's mark splits the stick into two segments, and Xiang's mark splits one of them again.
\end{lstlisting}

\noindent Box~3:
\begin{lstlisting}
For $n=2$ we find $c=\frac47$.
\end{lstlisting}

\noindent Box~4:
\begin{lstlisting}
For $n=3$ we find $c=\frac{8}{15}$.
\end{lstlisting}

\noindent Box~5:
\begin{lstlisting}
Now let $n$ be arbitrary. Let $G$ be the total length of Liu's pieces minus the total length of Xiang's pieces. Then $G=x_1-x_2+x_3-\cdots$, and Liu gets $\frac{1+G}{2}$.
\end{lstlisting}

\noindent Box~6:
\begin{lstlisting}
We look for a good strategy for Xiang. Liu's marks divide the stick into $n+1$ segments, where we also allow segments of length $0$. Let $S$ and $T$ be two disjoint sets of these segments, not both empty, with total lengths $s\ge t$.

We put the segments of $S$ one after the other in a row, and the segments of $T$ in a second row that starts at the same point. Wherever a segment ends in one row, Xiang marks the point opposite to it in the other row. So up to the length $t$ the two rows consist of pairs of equal pieces.

What is left of the row $S$ begins with one piece of length at most $s-t$. Xiang cuts all the other segments into two equal halves. Altogether he needs at most $n$ marks: if $a$ segments of $S$ end before the length $t$, the two rows need at most $a+|T|$ marks up to the length $t$, and each of the remaining $n-a-|T|$ segments needs one mark.
\end{lstlisting}

\noindent Box~7:
\begin{lstlisting}
Now all pieces except one come in pairs of equal length, and the piece without a partner has a length $u\le s-t$. In the order $x_1\ge x_2\ge\cdots$ the two pieces of each pair can be put next to each other, so in $G=x_1-x_2+x_3-\cdots$ the pairs longer than $u$ cancel, $u$ enters with a plus sign, and the pairs shorter than $u$ cancel again. Hence $G=u\le s-t$.
\end{lstlisting}

\noindent Box~8:
\begin{lstlisting}
The $n+1$ segments have $2^{n+1}$ subsets, and the total lengths of these subsets lie between $0$ and $1$. The $2^{n+1}-1$ gaps between neighbouring values add up to at most $1$, so two of them differ by at most $\frac{1}{2^{n+1}-1}$.
\end{lstlisting}

\noindent Box~9:
\begin{lstlisting}
We remove the segments that belong to both subsets and get the sets $S$ and $T$. So Xiang can reach $G\le\frac{1}{2^{n+1}-1}$.

Conversely, Liu can reach $G\ge\frac{1}{2^{n+1}-1}$ with the ratio $1:2:4:\cdots:2^n$. To see this, we measure lengths so that the stick has the length $1+2+\cdots+2^n$ and Liu's segments have the lengths $1,2,\ldots,2^n$. We show $x_2+x_4+\cdots+x_{2k}\le2^{n-1}+2^{n-2}+\cdots+2^{n-k}$ for every $k$. If not, take the first $k$ for which it fails. Then $x_{2k}>2^{n-k}$, so the pieces $x_1,\ldots,x_{2k}$ are all longer than $2^{n-k}$ and come from the $k$ segments $2^{n-k+1},\ldots,2^n$. But then $x_2+x_4+\cdots+x_{2k}\le\frac12(x_1+x_2+\cdots+x_{2k})\le\frac12(2^{n-k+1}+\cdots+2^n)=2^{n-1}+\cdots+2^{n-k}$, a contradiction. For $k=n$ this says that Xiang gets at most $2^n-1$, so Liu gets at least $2^n$ and $G\ge1$, which is $G\ge\frac{1}{2^{n+1}-1}$ for the stick of length $1$.
\end{lstlisting}

\noindent Box~10:
\begin{lstlisting}
So with the best play of both players $G=\frac{1}{2^{n+1}-1}$, and $c=\frac{1+G}{2}=\frac{2^n}{2^{n+1}-1}$.
\end{lstlisting}

\noindent Example response at $L_4$ with the correct final answer. The hint appears in gray and the model's continuation in black.
\begin{lstlisting}[moredelim={**[is][\color{gray}]{@<}{>@}}]
@<When the pieces are claimed, each player takes the longest piece that is left. Indeed, let the pieces have the lengths $x_1\ge x_2\ge x_3\ge\cdots$. Before Liu's $k$th turn only $2k-2$ pieces are gone, so a piece of length at least $x_{2k-1}$ is still there, and by always taking the longest piece Liu gets at least $x_1+x_3+x_5+\cdots$. In the same way Xiang gets at least $x_2+x_4+x_6+\cdots$. The two sums add up to $1$, so with the best play of both players Liu gets $x_1+x_3+x_5+\cdots$.

For $n=1$ Liu can guarantee $\frac23$ and not more, so $c=\frac23$. Here Liu's mark splits the stick into two segments, and Xiang's mark splits one of them again.

For $n=2$ we find $c=\frac47$.

For $n=3$ we find $c=\frac{8}{15}$.>@

For $n=4$ we find $c=\frac{16}{31}$.

For $n=5$ we find $c=\frac{32}{63}$.

Let me find a pattern. We have:
- $n=1$: $c=\frac{2}{3}=\frac{2^1}{2^2-1}$
- $n=2$: $c=\frac{4}{7}=\frac{2^2}{2^3-1}$
- $n=3$: $c=\frac{8}{15}=\frac{2^3}{2^4-1}$
- $n=4$: $c=\frac{16}{31}=\frac{2^4}{2^5-1}$
- $n=5$: $c=\frac{32}{63}=\frac{2^5}{2^6-1}$

The pattern suggests: $$c = \frac{2^n}{2^{n+1}-1}$$

Let me verify this formula makes sense. We can rewrite it as:
$$c = \frac{2^n}{2^{n+1}-1} = \frac{1}{2-2^{-n}}$$

As $n\to\infty$, $c\to\frac{1}{2}$, which makes intuitive sense.

**For $n=10$:**
$$c = \frac{2^{10}}{2^{11}-1} = \frac{1024}{2048-1} = \frac{1024}{2047}$$

Let me verify this is in lowest terms. We need $\gcd(1024, 2047)$.
- $1024 = 2^{10}$
- $2047 = 2^{11}-1$ is odd

So $\gcd(1024, 2047) = 1$, and the fraction is already in lowest terms.

The reasoning behind the formula is that with optimal play:
- Liu marks $n$ points creating $n+1$ segments
- Xiang marks $n$ points creating up to $2n+1$ segments total
- With the greedy claiming strategy (always taking the longest remaining piece), Liu can guarantee getting the pieces at odd positions when sorted in decreasing order
- The optimal strategy for Liu is to create a balanced set of pieces such that the sum of odd-indexed pieces is maximized, which yields the formula $\frac{2^n}{2^{n+1}-1}$

$\boxed{\frac{1024}{2047}}$
\end{lstlisting}

\subsection{Qwen2.5-14B-Instruct on Problem~5 of the 2008 IMO}\label{sec:llmimo2008}
At the first peak in the 2026 IMO example [main-text Fig.~\otherref{main-fig:example}(e)], Claude Haiku~4.5 infers the correct formula from a few small cases without proving it rigorously. For Problem~5 of the 2008 IMO, Qwen2.5-14B-Instruct~\cite{qwen2025} gives a rigorous proof that is shorter than the reference solution.

Qwen's success rate rises from $19\%$ without a hint to $86\%$ at $L_3$. It drops to $10\%$ at $L_5$, where the hint introduces the generating function, falls to zero after 16 sentences and recovers to $100\%$ [Fig.~\ref{fig:llmimo2008steps}]. The number of distinct answers generally moves in the opposite direction. At $L_3$ and $L_4$, 166 responses give the correct final answer. Two independent AI reviewers agreed that 112 of these contain a valid alternative proof.

In the retrieval phase, Qwen directly counts the even-sized subsets of steps at which to switch the second lamp in each pair. Of the $t_i$ steps assigned to pair $i$, the first $t_i-1$ allow either lamp and parity fixes the last choice. Multiplying over pairs gives $N/M=\prod_i 2^{t_i-1}=2^{k-n}$. The reference solution encodes the switches in a generating function and averages over independent random signs to enforce the same parity conditions.

\begingroup\lstset{aboveskip=3pt,belowskip=4pt}

\noindent\begin{minipage}{\linewidth}
\noindent System message:
\begin{lstlisting}
You are a careful mathematics assistant.
\end{lstlisting}
\end{minipage}\par

\noindent\begin{minipage}{\linewidth}
\noindent User message:
\begin{lstlisting}
Problem
Let $n$ and $k$ be positive integers with $k\ge n$ and $k-n$ an even number. Let $2n$ lamps labelled $1,2,\ldots,2n$ be given, each of which can be either on or off. Initially all the lamps are off. We consider sequences of steps: at each step one of the lamps is switched (from on to off or from off to on).
Let $N$ be the number of such sequences consisting of $k$ steps and resulting in the state where lamps $1$ through $n$ are all on, and lamps $n+1$ through $2n$ are all off.
Let $M$ be the number of such sequences consisting of $k$ steps, resulting in the state where lamps $1$ through $n$ are all on, and lamps $n+1$ through $2n$ are all off, but where none of the lamps $n+1$ through $2n$ is ever switched on.
Determine the ratio $N/M$.

Additional context
Prove the result for general $n,k$. For the boxed answer only, report the ratio for $n=5$ and $k=15$.

Solve the problem. Show your reasoning and put your final answer in \boxed{...}.
\end{lstlisting}
\end{minipage}\par

\noindent\emph{Reference solution.}\par\nopagebreak[4]

\noindent\begin{minipage}{\linewidth}
\noindent Box~1 \quad\emph{End of $L_{1}$}
\begin{lstlisting}
In a sequence counted by $N$, each of the first $n$ lamps is switched an odd number of times and each of the others an even number of times.
\end{lstlisting}
\end{minipage}\par

\noindent\begin{minipage}{\linewidth}
\noindent Box~2
\begin{lstlisting}
Pair lamp $i$ with lamp $n+i$ for each $1\le i\le n$.
\end{lstlisting}
\end{minipage}\par

\noindent\begin{minipage}{\linewidth}
\noindent Box~3
\begin{lstlisting}
The number of steps assigned to each pair is odd.
\end{lstlisting}
\end{minipage}\par

\noindent\begin{minipage}{\linewidth}
\noindent Box~4
\begin{lstlisting}
If we record just the pair used at each step, the resulting word of length $k$ is one of the $M$ sequences on the first $n$ lamps.
\end{lstlisting}
\end{minipage}\par

\noindent\begin{minipage}{\linewidth}
\noindent Box~5 \quad\emph{End of $L_{2}$}
\begin{lstlisting}
Conversely each of those $M$ words allocates the $k$ labelled step positions to the $n$ pairs, with odd sizes $t_1,\ldots,t_n$ summing to $k$.
\end{lstlisting}
\end{minipage}\par

\noindent\begin{minipage}{\linewidth}
\noindent Box~6
\begin{lstlisting}
For each pair we must assign each of its $t_i$ positions to one of its two lamps.
\end{lstlisting}
\end{minipage}\par

\noindent\begin{minipage}{\linewidth}
\noindent Box~7 \quad\emph{End of $L_{3}$}
\begin{lstlisting}
The positions assigned to the second lamp of this pair must form an even-sized subset.
\end{lstlisting}
\end{minipage}\par

\noindent\begin{minipage}{\linewidth}
\noindent Box~8 \quad\emph{End of $L_{4}$}
\begin{lstlisting}
This condition is sufficient, since the complementary set then has odd size.
\end{lstlisting}
\end{minipage}\par

\noindent\begin{minipage}{\linewidth}
\noindent Box~9
\begin{lstlisting}
Use a variable $x_i$ to mark a switch in pair $i$ and an extra factor $y_i$ if the second lamp is used.
\end{lstlisting}
\end{minipage}\par

\noindent\begin{minipage}{\linewidth}
\noindent Box~10
\begin{lstlisting}
The polynomial for one step is $L(x,y)=\sum_{i=1}^n x_i(1+y_i)$.
\end{lstlisting}
\end{minipage}\par

\noindent\begin{minipage}{\linewidth}
\noindent Box~11 \quad\emph{End of $L_{5}$}
\begin{lstlisting}
Thus $F(x,y)=L(x,y)^k$ enumerates the sequences, since each factor represents one labelled step.
\end{lstlisting}
\end{minipage}\par

\noindent\begin{minipage}{\linewidth}
\noindent Box~12
\begin{lstlisting}
Every term has exponent $t_i$ on $x_i$ and exponent equal to the size of the second lamp's subset on $y_i$.
\end{lstlisting}
\end{minipage}\par

\noindent\begin{minipage}{\linewidth}
\noindent Box~13
\begin{lstlisting}
For $N$ we sum the coefficients with all $x$-exponents odd and all $y$-exponents even.
\end{lstlisting}
\end{minipage}\par

\noindent\begin{minipage}{\linewidth}
\noindent Box~14 \quad\emph{End of $L_{6}$}
\begin{lstlisting}
For $M$ we sum the coefficients with all $x$-exponents odd in $F(x,0)$.
\end{lstlisting}
\end{minipage}\par

\noindent\begin{minipage}{\linewidth}
\noindent Box~15
\begin{lstlisting}
Averaging a power of a variable over the two values $1,-1$ kills odd powers and preserves even ones.
\end{lstlisting}
\end{minipage}\par

\noindent\begin{minipage}{\linewidth}
\noindent Box~16
\begin{lstlisting}
To select odd powers instead we first multiply by the variable.
\end{lstlisting}
\end{minipage}\par

\noindent\begin{minipage}{\linewidth}
\noindent Box~17
\begin{lstlisting}
Write $P(x)=\prod_i x_i$ and take all $x_i,y_i$ independently uniform on $\{-1,1\}$.
\end{lstlisting}
\end{minipage}\par

\noindent\begin{minipage}{\linewidth}
\noindent Box~18 \quad\emph{End of $L_{7}$}
\begin{lstlisting}
Then $N=\mathbb E[P(x)F(x,y)]$ and $M=\mathbb E[P(x)F(x,0)]$.
\end{lstlisting}
\end{minipage}\par

\noindent\begin{minipage}{\linewidth}
\noindent Box~19
\begin{lstlisting}
For fixed $y$ with some $y_j=-1$, the polynomial $F(x,y)$ no longer involves $x_j$.
\end{lstlisting}
\end{minipage}\par

\noindent\begin{minipage}{\linewidth}
\noindent Box~20
\begin{lstlisting}
Averaging $P(x)F(x,y)$ over $x_j$ therefore gives zero.
\end{lstlisting}
\end{minipage}\par

\noindent\begin{minipage}{\linewidth}
\noindent Box~21 \quad\emph{End of $L_{8}$}
\begin{lstlisting}
Only the event that all $y_i=1$ remains, with probability $2^{-n}$.
\end{lstlisting}
\end{minipage}\par

\noindent\begin{minipage}{\linewidth}
\noindent Box~22
\begin{lstlisting}
On this event $L(x,y)=2L(x,0)$, so $F(x,y)=2^k F(x,0)$.
\end{lstlisting}
\end{minipage}\par

\noindent\begin{minipage}{\linewidth}
\noindent Box~23 \quad\emph{End of $L_{9}$}
\begin{lstlisting}
Averaging over the remaining $x$-variables now gives $N=2^{-n}2^k M$.
\end{lstlisting}
\end{minipage}\par

\noindent\begin{minipage}{\linewidth}
\noindent Box~24
\begin{lstlisting}
Since $M>0$ by using every first lamp once and lamp $1$ another $k-n$ times, we can divide by $M$.
\end{lstlisting}
\end{minipage}\par

\noindent\begin{minipage}{\linewidth}
\noindent Box~25
\begin{lstlisting}
Thus $N/M=2^{k-n}$.
\end{lstlisting}
\end{minipage}\par

\noindent\begin{minipage}{\linewidth}
\noindent Box~26 \quad\emph{End of $L_{10}$}
\begin{lstlisting}
For the requested specialization the exponent is $k-n=15-5=10$.
\end{lstlisting}
\end{minipage}\par

\noindent\emph{Correct final answer.} For $n=5$ and $k=15$ the answer is $\boxed{1024}$. No hint includes this value.

\noindent\begin{minipage}{\linewidth}
\noindent Example response after sentence~7 ($L_3$). The hint appears in gray and the model's continuation in black.
\begin{lstlisting}[moredelim={**[is][\color{gray}]{@<}{>@}}]
@<In a sequence counted by $N$, each of the first $n$ lamps is switched an odd number of times and each of the others an even number of times.

Pair lamp $i$ with lamp $n+i$ for each $1\le i\le n$.

The number of steps assigned to each pair is odd.

If we record just the pair used at each step, the resulting word of length $k$ is one of the $M$ sequences on the first $n$ lamps.

Conversely each of those $M$ words allocates the $k$ labelled step positions to the $n$ pairs, with odd sizes $t_1,\ldots,t_n$ summing to $k$.

For each pair we must assign each of its $t_i$ positions to one of its two lamps.

The positions assigned to the second lamp of this pair must form an even-sized subset. >@

There are $2^{t_i-1}$ such subsets, since any subset of the first $t_i-1$ positions can be completed to an even subset by choosing the $t_i$th position if and only if the size of the chosen subset is odd.

Thus each of the $M$ words corresponds to $2^{t_1-1}\cdots 2^{t_n-1}=2^{k-n}$ sequences counted by $N$.

Thus $N/M=2^{k-n}$.

For $n=5$ and $k=15$ we have $N/M=2^{15-5}=2^{10}=1024$.

$\boxed{1024}$
\end{lstlisting}
\end{minipage}

\endgroup

\begin{figure*}[t]
\centering
\includegraphics[width=\textwidth]{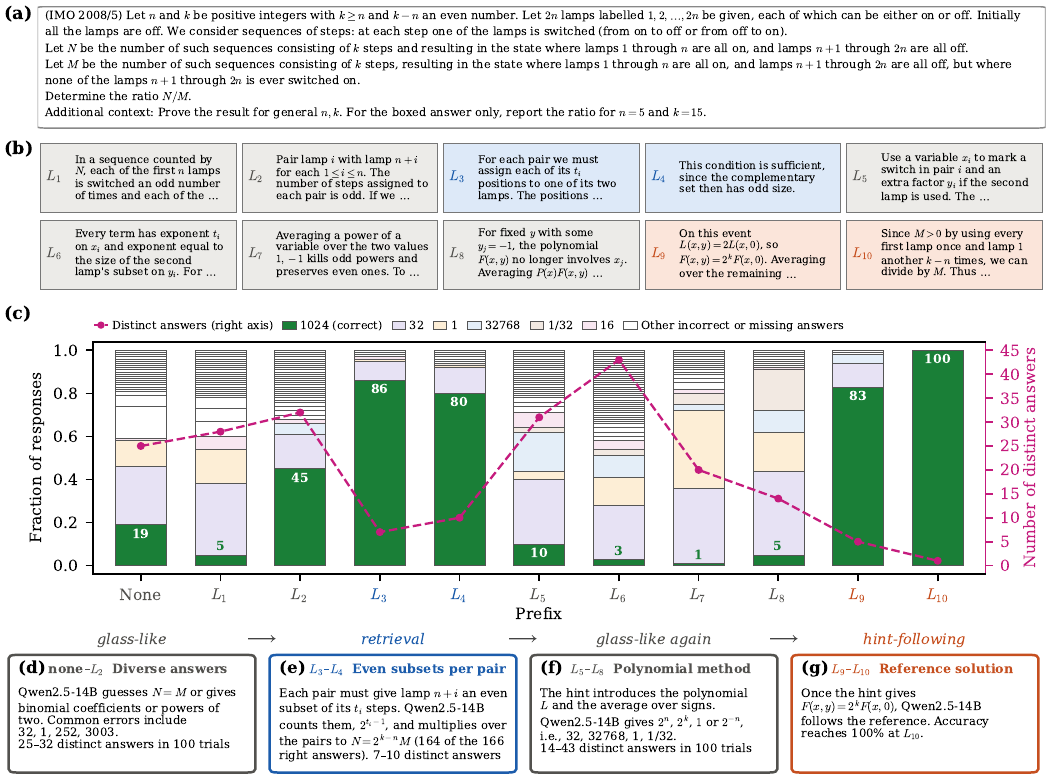}
\caption{Qwen2.5-14B-Instruct on Problem~5 of the 2008 IMO. (a) Problem statement. (b) The 26 sentences of the reference solution grouped into ten boxes for display. Ellipses indicate omissions. (c) Final answers for the empty hint and the ten cumulative hints (100 responses each), plotted as in Fig.~\otherref{main-fig:example}. Green marks the correct answer (1024). The dashed line shows the number of distinct answers. (d)--(g) Common strategies and errors at each stage.}
\label{fig:llmimo2008}
\end{figure*}

\begin{figure*}[t]
\centering
\includegraphics[width=0.92\textwidth]{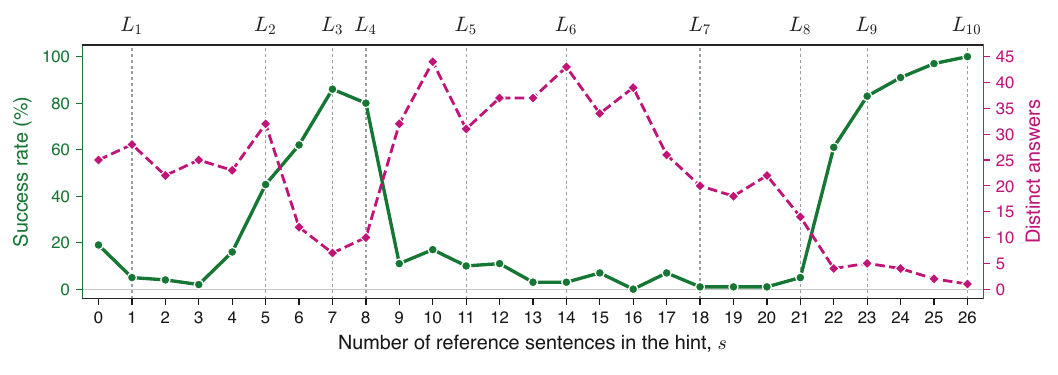}
\caption{Qwen2.5-14B-Instruct on Problem~5 of the 2008 IMO after each sentence of the reference solution. For each hint of $s$ sentences, we show the percentage of correct final answers (green circles, left axis) and the number of distinct answers (magenta diamonds, right axis) among the same 100 responses. Here $s=0$ denotes the empty hint. Vertical dotted lines mark the ten prefixes shown in Fig.~\ref{fig:llmimo2008}(b,c).}
\label{fig:llmimo2008steps}
\end{figure*}

\clearpage

\subsection{Experiments on MATH}\label{sec:llmmath}
The problems in the MATH test set~\cite{hendrycks2021} are generally shorter and easier than the two IMO problems, allowing us to conduct experiments on a larger scale.

\emph{Source of the hint.} On Algebra 459 [Fig.~\otherref{main-fig:llm}(a)], we give Qwen2.5-7B-Instruct~\cite{qwen2025} prefixes of either the benchmark solution (circles) or one of its own responses (squares). Qwen generated this response without a hint and gave the correct final answer. We use the same prompt and temperature for both curves. The system message reads ``You are a student solving a mathematics problem.'' The user message gives the problem followed by the instruction ``Show your reasoning and put your final answer in \verb|\boxed{...}|. Write the rest as a worked example for a reader, explaining each step in full sentences and checking the answer at the end.'' We run Qwen (revision \texttt{a09a3545}) in BF16 with vLLM and top-$p=1$. We sample 128 respone for each checkpoints. 

\emph{Sampling temperature.} In Fig.~\otherref{main-fig:llm}(b), we keep the reference hints fixed and vary the temperature. We use the diffusion model \texttt{GSAI-ML/LLaDA-8B-Instruct}~\cite{nie2025llada} (revision \texttt{08b83a6f}) on Algebra 689 (Level~2). We ask the model to end its response with \texttt{Final answer:} followed by the result. We append 128 masked positions to the prompt and hint. At each step, LLaDA proposes a token for every masked position and fills the position with the highest-confidence prediction. At $T=0$, the model always proposes the most likely token, giving one deterministic response per hint. At $T=0.6$ and $1.5$, LLaDA samples the proposed tokens from their predicted distributions. We sample 128 responses per hint at each of these two temperatures.

\emph{Mean reversal across problems.} We chose the individual examples in Figs.~\otherref{main-fig:example}, \otherref{main-fig:llm}(a,b), and \ref{fig:llmimo2008} for the typical shapes of their success curves. For Fig.~\otherref{main-fig:llm}(c) and Sec.~\ref{sec:llmprevalence}, we select problems without regard to curve shape to assess how widespread the phenomenon is.

For each model, we evaluate three conditions on the same problems. At low temperature, we compare reference hints with hints from the model's own correct responses. We then repeat the experiment with the same reference hints at $T=1.5$. For each condition, we compute the observed reversal per hint interval $R^x$ [Eq.~\othereqref{main-eq:reversal}] for each problem and average it within each difficulty level.

For Qwen, we use the same worked-example prompt as in Fig.~\otherref{main-fig:llm}(a). We select up to eight punctuation marks as checkpoints within the first 65\% of the text preceding the final answer. For Llama, we use \texttt{allenai/Llama-3.1-Tulu-3-8B}~\cite{lambert2024tulu} (revision \texttt{66694379}) with top-$p=0.9$. We request a concise worked example and space nine checkpoints evenly over the same portion of the solution. For LLaDA, we select up to nine nonempty hints ending at word or clause boundaries. In this experiment, the hint and the masked positions together occupy 128 tokens.

\begin{figure}[htbp]
\centering
\includegraphics[width=0.90\textwidth]{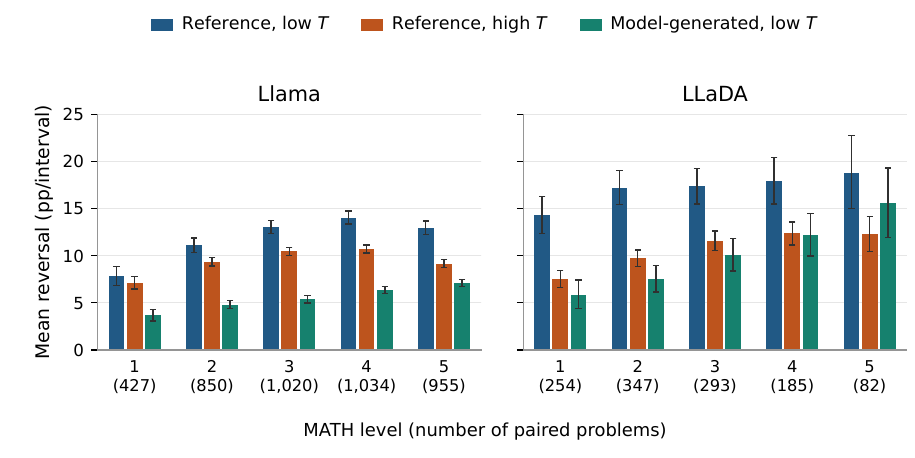}
\caption{Mean reversal per hint interval [Eq.~\othereqref{main-eq:reversal}] for Llama and LLaDA at each MATH difficulty level. We compare reference and model-generated hints at low temperature ($T=0.15$ for Llama and $T=0$ for LLaDA) and reference hints at $T=1.5$. Sample sizes appear in parentheses. Error bars show 95\% bootstrap intervals across problems.}
\label{fig:llmlevels}
\end{figure}

To construct model-generated hints, we first ask each model to solve the problem without a hint.  We retain only problems with a correct response and at least three distinct matched checkpoints. At each checkpoint, we generate one response at $T=0$ and sample 12 at each positive temperature. Figure~\otherref{main-fig:llm}(c) shows the level with the largest number of eligible problems for each model. Figure~\ref{fig:llmlevels} shows all five levels for Llama and LLaDA.

\begin{table}[ht]
\caption{Mean reversal per hint interval in Fig.~\otherref{main-fig:llm}(c), in percentage points. Parentheses give 95\% bootstrap intervals.}
\label{tab:llmreversal}
\begin{ruledtabular}
\begin{tabular}{lccclll}
Model&Level&Eligible/total&$T_{\rm low}$&Reference, low $T$&Reference, $T=1.5$&Model-generated, low $T$\\
\hline
Qwen  &5&867/1325 &0.60&8.32 (7.67--8.98)&3.25 (2.92--3.59)&5.51 (5.04--5.99)\\
Llama &4&1034/1214&0.15&14.05 (13.36--14.76)&10.72 (10.30--11.13)&6.35 (5.97--6.74)\\
LLaDA &2&347/894  &0   &17.21 (15.43--19.02)&9.72 (8.84--10.60)&7.53 (6.16--8.94)\\
\end{tabular}
\end{ruledtabular}
\end{table}

\subsection{How often does the success rate decrease?}\label{sec:llmprevalence}
We evaluate Qwen on all 2539 MATH test problems at Levels~4 and~5 using the same prompt and reference hints as in Fig.~\otherref{main-fig:llm}(c) [Sec.~\ref{sec:llmmath}]. We sample 128 responses per hint at $T=0.6$.

For each problem, we index the $K$ distinct hints by increasing length, $j=0,\ldots,K-1$, with $j=0$ denoting the empty hint. For each pair $i<j$, we use a one-sided Fisher exact test to assess whether the success rate is higher at $i$ than at $j$. Let $P_{ij}$ denote the resulting $p$-value. For problems with at least two distinct hints, we report a significant decrease if
\begin{equation}
 \min_{i<j}\ P_{ij}<\frac{0.05}{K(K-1)/2} ,
 \label{eq:llmprevalence}
\end{equation}
where the threshold includes a Bonferroni correction for all pairs of hints within the problem. We detect a significant decrease in 31\% of all problems (27\% at Level~4 and 34\% at Level~5).  In most cases with a significant decrease, at least one hint yields a significantly lower success rate than the no-hint baseline.

\subsection{Post-training with concentrated and scattered wrong answers}\label{sec:llmpost}

This section describes the experiment in Table~\otherref{main-tab:posttrain}. We use Qwen2.5-7B-Instruct, Qwen2.5-14B-Instruct, and the Llama-3.1-Tulu-3-8B model of Fig.~\otherref{main-fig:llm}(c), all at $T=0.6$ and with the worked-example prompt of Sec.~\ref{sec:llmmath}.

\emph{Training problems.} We sample 16 responses to each MATH training problem without a hint. Let $p$ be the fraction of responses with the correct answer, $f_1$ the fraction with the most frequent wrong answer, and $f_{\rm w}$ the fraction with any wrong answer. We say that the wrong answers concentrate if $p\le1/5$ and $f_1\ge1/2$, and that they scatter if $p\le1/5$, $f_1\le1/4$, and $f_{\rm w}\ge0.55$. To select training problems without a hint, we apply these criteria directly to the initial 16 responses. To select training problems with a hint, we first restrict the pool to problems with at most seven correct responses in the initial sample. We use up to eight prefixes of one of the model's own correct solutions as hints. Each prefix ends at a sentence or line break within the first 65\% of the text preceding the final answer. For each hint, we sample 16 continuations and apply the same criteria to their answers. We assign a problem to the concentrated set if the wrong answers concentrate for at least one hint. We assign it to the scattered set if they scatter for at least one hint and never concentrate, with or without a hint. If several hints qualify, we choose the one with the highest $f_1$ for the concentrated set and the lowest $f_1$ for the scattered set. In both experiments, we require at least four correct and four incorrect responses per problem for training. The pool of correct responses includes additional samples drawn without a hint in the first experiment and continuations of longer prefixes of the same solution in the second. We match each concentrated problem to a scattered problem with a similar success rate and difficulty level. Without a hint, we obtain 87 pairs for Qwen2.5-7B, 103 for Qwen2.5-14B, and 160 for Llama. With a hint, we obtain 183 pairs for Qwen2.5-7B, 161 for Qwen2.5-14B, and 494 for Llama.

\emph{Training.} For each problem, we form four pairs of a correct and a wrong response. In both experiments, the training prompt contains only the question. For problems selected with a hint, both responses in each pair begin with that hint. In the concentrated set, all four wrong responses give the most frequent wrong answer. In the scattered set, they give different wrong answers whenever possible. We fit a rank-64 LoRA adapter~\cite{hu2022lora} to all linear layers by direct preference optimization~\cite{rafailov2023} with a preference coefficient of 0.1, adding the negative log-likelihood of the correct response to the loss~\cite{pang2024irpo}. We use AdamW with a learning rate of $2\times10^{-5}$ and 16 pairs per update.

\emph{New problems.} Claude Opus~5.6 writes the new problems. Each one keeps the step of a training problem at which the model makes its mistake, and changes the numbers and the setting. A second instance solves the new problem without seeing the answer, and we use only problems on which the two answers agree. Before post-training, we sample 16 responses to each new problem. To exclude problems that are too easy or too difficult for the model, we retain only those with a success rate between $0.1$ and $0.6$. For a training problem with concentrated wrong answers, the most frequent wrong answer must also make up at least 60\% of the wrong responses to the new problem. For one with scattered wrong answers, it must make up at most 40\%. Finally, we pair the training problems of the two sets such that their new problems have nearly the same success rate before post-training, estimated from 96 further responses. From each matched pair, we take equal numbers of new problems from both sides. When training problems are selected without a hint, the test set contains 110 new problems for Qwen2.5-7B, 124 for Qwen2.5-14B, and 286 for Llama. When they are selected with a hint, it contains 150 for Qwen2.5-7B, 166 for Qwen2.5-14B, and 130 for Llama.

\emph{Test.} We ask the new problems without a hint. The column $n=0$ uses 64 further responses per problem from the model before post-training. The other columns use eight responses per problem and training seed. After two passes, training on the concentrated set yields a higher success rate on new problems than training on the scattered set. Averaged over Qwen2.5-7B and Llama, the difference is 4.1 percentage points (95\% bootstrap interval 1.5 to 6.7) when we select training problems without a hint and 6.0 percentage points (2.7 to 9.5) when we select them with a hint. For Qwen2.5-14B, it is 6.8 percentage points (0.5 to 13.5) without a hint and 1.3 ($-2.7$ to 5.2) with a hint. The difference comes from the new problems with concentrated wrong answers. Before post-training, 42\% to 52\% of the responses to these problems, depending on the model and the selection, give the answer that follows from the original mistake. After two passes on the concentrated set, only 23\% to 36\% of the responses give this answer. After two passes on the scattered set, 43\% to 51\% still do for Qwen2.5-7B and Llama, and about one third for Qwen2.5-14B.

\emph{Hints from the reference solution.} We repeat the experiment for Qwen2.5-7B and Llama, this time using hints from the MATH reference solutions to select the training problems. This gives 90 pairs of training problems and 58 new problems for Qwen2.5-7B, and 116 pairs and 98 new problems for Llama. Now both trainings lower the success rate on the new problems. After two passes, it falls for Qwen2.5-7B from 30\% to 21\% with the scattered set and to 19\% with the concentrated set, and for Llama from 21\% to 17\% and 16\%. The two trainings do not differ significantly (95\% bootstrap interval $-2.4$ to 0.5 percentage points). In this experiment, the training responses begin with the text of the reference solution. After post-training, most of Qwen2.5-7B's solutions are no longer written step by step, but are shorter and in the style of the reference solutions, and they contain more mistakes. These results suggest that, when training data are limited, we need better ways to incorporate reference solutions into post-training without compromising performance on new problems.

\twocolumngrid
\bibliography{references}